# Impact dynamics of power-law fluid droplets on hydrophobic substrates: A lattice Boltzmann study

Haopeng Huang[1], Fuzhou Zhu[1], Chunhua Zhang[2], Baochao Shan[3], Lin Chen[4], Liang Wang[1, a)], Gui Lu[1]

[1] School of Energy Power and Mechanical Engineering, North China Electric Power University, Beijing 102206, China

[2] School of Energy and Power Engineering, North University of China, Taiyuan, Shanxi 030051, China

[3] Centre for Interdisciplinary Research in Fluids, Institute of Mechanics, Chinese Academy of Sciences, Beijing 100190, China

[4] Analytical Instrumentation Center, North China Electric Power University, Beijing 102206, China

a) Author to whom correspondence should be addressed: wlsa0612@ncepu.edu.cn

# Abstract

The impact dynamics of power-law fluid droplets on hydrophobic substrates are investigated using a non-orthogonal multiple-relaxation-time pseudopotential lattice Boltzmann method coupled with the Ostwald-de Waele power-law viscosity model. Simulations cover power-law indices ($n$) of 0.4~1.6 and Weber numbers ($We$) of 8~150. Three distinct impact modes are identified: deposition after contact, air-film-mediated non-contact bouncing and contact bouncing. By altering the magnitude and spatial distribution of apparent viscosity, the power-law index influences droplet-bottom deformation, near-wall radial flow and capillary-driven retraction, whereas the Weber number strongly affects the formation of liquid-solid connections. Together, these parameters influence mode transitions by affecting air-film continuity during impact and whether established liquid-solid connections disappear during retraction. At higher Weber numbers, hollow liquid rings, slender liquid columns and satellite droplets may form during retraction. An $n$-$We$ phase diagram is constructed, with empirical correlations developed to characterize the transition boundaries. The dimensionless contact times for non-contact bouncing are shorter than those for contact bouncing, as the latter requires retraction of the wetted region and elimination of liquid-solid connections before detachment. The maximum spreading factor generally increases with the Weber number but varies nonmonotonically with the power-law index. Droplets attaining comparable maximum spreading factors may nevertheless exhibit different impact modes and contact times. These findings deepen the understanding of how rheological responses and impact inertia jointly influence non-Newtonian droplet impact through near-wall interfacial dynamics.

# 1. Introduction

Droplet dynamics are widely encountered in natural processes and engineering applications, including inkjet printing [1], self-cleaning, snow and ice prevention [2], and droplet erosion [3]. Investigating the dynamics of droplets impacting solid walls provides important guidance for advancing these applications. In spray cooling, the spreading area and the contact time of atomized droplets impacting heated walls have been identified as key factors governing heat transfer efficiency [4]. In agriculture and surface engineering, improving droplet impact behavior on plant leaves can effectively increase pesticide utilization [5]. In addition, patterned surfaces with asymmetric topographies or wettability distributions can induce directional spinning and bouncing of impacting droplets [6], which can in turn drive the directional motion of suspended substrates and be applied to the design of new microscale energy conversion devices. Droplet-based hybrid electricity generators are also under recent investigation [7]. Therefore, the behavior and dynamics of droplets impacting solid walls have attracted considerable attention. A review of this field is provided in Ref. [8].

When a droplet impacts a surface, it will undergo the spreading and retraction processes and subsequently bounces off the surface if sufficient energy remains. Many research interests have focused on this phenomenon with Newtonian droplets. The kinematics and dynamics of droplet impact on solid surfaces have been relatively well understood till now. It is revealed that Newtonian droplet impact is influenced by many complex factors, among which the Weber number ($We$) and surface wettability have particularly pronounced effects [9,10]. Through extensive experiments, Rioboo *et al*. [9] classified ethanol droplet impact into six modes: adhesion, which can be subdivided into spherical and film-like forms according to Bai *et al*. [10], crown splashing, fingering splashing, partial bouncing, complete bouncing, and receding breakup. They noted that reducing surface tension promotes crown splashing, whereas increasing viscosity suppresses breakup. Wu *et al*. [11] have reported that increasing $We$ increases the maximum spreading factor ($\beta_{max}$) while delays the time at which the maximum spreading is reached [12]. For superhydrophobic surfaces, Antonini *et al*. [13] investigated the impact of droplet on a superhydrophobic surface over a certain range of $We$ and found that the contact time $t_{\mathrm{c}}$ is independent of impact velocity and increases only with the initial droplet radius. It was also shown that at moderate $We$, the advancing contact angle significantly affects $\beta_{max}$ and the spreading time, while at high $We$, $\beta_{max}$ depends only on $We$ and approaches a common value. Based on Taylor's spring-mass analogy, Xu *et al*. analyzed the droplet impact on surfaces and found that the critical Weber number $We_{\mathrm{cr}}$ separating bouncing from breakup in the Leidenfrost state is not constant [14]. For smaller droplets, the critical Weber number increases substantially with the decrease of droplet size [15]. Wang experimentally showed that the droplet retraction rate generally increases with surface hydrophobicity while is influenced by impact velocity and the dynamical mechanisms operating at different stages of retraction [16]. Fukai *et al*. [17] pointed out that the droplet impact velocity has a more pronounced influence on spreading on surfaces with larger contact angles. Reyssat *et al*. [18] further confirmed the suppression of superhydrophobicity on the contact angle hysteresis and found that droplets descending along a inclined superhydrophobic surface exhibit nearly frictionless and free-fall-like acceleration. Farshchian *et al*. [19] experimentally investigated the impact of droplet on heterogeneous surfaces with pronounced wettability contrasts. They found that when a droplet makes slight contact with a hydrophilic region, the asymmetric force resulting from the hydrophilic and hydrophobic difference during retraction causes directional bouncing toward the hydrophilic region. Furthermore, the fraction of the contact area overlapping the hydrophilic region at maximum spreading leads to different outcomes, i.e., a small fraction produces partial separation and directional bouncing, whereas a larger fraction produces strong pinning in the hydrophilic region. The combined effects cause the entire droplet to slide toward the region without bouncing.

It should be noted that Newtonian fluids are the idealization of real fluids under certain flow conditions, and real fluids that account for viscosity are in fact non-Newtonian [20,21]. The rheological properties of non-Newtonian fluids make droplet dynamics considerably more complex than Newtonian fluids. In recent years, the impact of non-Newtonian droplet on solid surfaces has attracted increasing attention. Bartolo [22] added trace amounts of flexible polymers to droplets and found that although the solution shear viscosity remained close to that of water, retraction after high-speed impact on hydrophobic surfaces was substantially slowed to suppress bouncing and promoting deposition. They attributed this behavior to normal stresses generated by polymer-chain stretching in the high-shear region near the contact line. These elastic stresses directly oppose the surface tension driving retraction and thus delay the droplet retraction. Zhang *et al*. [23] numerically investigated the three-dimensional impact and spreading of Oldroyd-B droplets on an inclined hydrophilic surface. The effects of the Weissenberg number ($Wi$), Weber number, and inclination angle are systematically examined on droplet dynamics. They found that elastic effects strongly influence the droplet deformation at moderate $Wi$ but become weaker at lower or higher $Wi$. With the increase of $We$, the droplet reaches the maximum deformation more rapidly, while increasing the inclination angle markedly intensifies the droplet oscillation with more complex spreading. Nigen experimentally investigated the impact dynamics of petroleum-jelly droplets with an apparent yield stress on a dry and smooth Plexiglas surface. Their findings indicate that at low impact velocities, the droplets initially behaved like deformable solids and then underwent prolonged creep under gravity, while at higher impact velocities, the droplets spread rapidly, and spreading stopped abruptly once the internal stress fell below the yield stress. It was reported that the droplet retraction was completely suppressed because surface tension was insufficient to overcome the yield stress. They further found that for the Bingham number ranges as $Bi < 4 \times 10^3$, increasing the impact velocity substantially will increase the maximum spreading diameter and greatly shorten the time required for spreading to cease [21]. Luu *et al*. experimentally investigated the impact dynamics of yield-stress droplets on solid walls and observed three typical impact behaviors. Their results showed that the elasticity dominates the dynamics of yield-stress fluids in highly unsteady flows, while the surface tension and wettability play relatively minor roles [24]. Saïdi *et al*. found that the yield stress suppresses both inertial spreading and capillary retraction during droplet impact. As the yield stress increases, the spreading diameter and retraction amplitude decrease, and the final droplet shape depends on the impact velocity [25].

As a simple but important class of non-Newtonian fluids, previous studies have also investigated the impact dynamics of droplets with power-law rheology. An and Lee experimentally found that droplet spreading and retraction are jointly influenced by shear-dependent viscosity, impact velocity, and wall wettability. It was reported that xanthan gum solution (XTGS) droplets spread farther and retract faster than glycerol droplets[26]. Biroun *et al*. experimentally investigated XTGS droplets of different concentrations impacting superhydrophobic surfaces. They found that increasing the XTGS concentration substantially changes the maximum spreading diameter and solid-liquid contact time, while the droplet morphology during bouncing evolves from a conventional jet-like shape toward more complex forms, including mushroom-like shapes. These observations demonstrate the important influence of non-Newtonian rheology on droplet retraction and bouncing [27]. Liu investigated XTGS droplet impact with particular emphasis on the effect of XTGS concentration. They found that the concentration has a relatively small influence on spreading but a pronounced influence on retraction [28]. Cai *et al*. found that shear-thinning droplets have a nonuniform internal apparent viscosity distribution during impact. The higher apparent viscosity near the wall impedes retraction of the three-phase contact line and thus suppresses bouncing. Their parametric analysis showed that the maximum spreading factor $\beta_{max}$ increases with impact velocity, whereas decreasing the power-law index ($n$) enhances pinning and further suppresses bouncing [29]. More recently, Mobaseri *et al*. combined experiments, numerical simulations, and scaling analysis to establish a predictive framework for maximum droplet spreading that accounts for both shear-thinning and shear-thickening behavior [30].

The above studies have revealed the important effects of power-law rheology on the droplet maximum spreading and bouncing. However, it is necessary to further investigate the impact dynamics coupling the droplet spreading and retraction as well as the mechanisms underlying the morphological transitions over a wide range of power-law indices and Weber numbers. To this end, the present work focuses on the impact of power-law droplets using the lattice Boltzmann method (LBM) simulations over a broad parameter range. Accordingly, the impact dynamics of a droplet impacting a solid surface with contact angle $\theta_c = 130^{\circ}$ are studied under $8 \leq We \leq 150$ and $0.4 \leq n \leq 1.6$. A comprehensive analysis is performed for the droplet spreading, retraction, and detachment processes on solid surfaces. This study identifies three typical impact modes and provides a *We-n* impact mode map with fitted formulae to predict the critical Weber numbers. This research outlines a framework for the impact modes of power-law droplets on a flat substrate and provides meaningful guidance in connecting non-Newtonian droplet impact dynamics and engineering design.

# 2. Methods

## 2.1. Ostwald-de Waele viscosity model

This study considers the impact of power-law fluid droplets on a solid surface. Unlike Newtonian droplets, the dynamic viscosity $\mu$ of a power-law fluid is not constant but is a function of the shear rate $\dot{\boldsymbol{\gamma}}$, commonly referred to as the apparent viscosity $\mu_{pl}(\dot{\boldsymbol{\gamma}})$. Here, $\dot{\boldsymbol{\gamma}}$ is related to the strain-rate tensor $\boldsymbol{S} = \nabla \boldsymbol{u} + (\nabla \boldsymbol{u})^T$ via $\dot{\boldsymbol{\gamma}} = \frac{1}{2}\boldsymbol{S}$. The apparent viscosity of power-law fluid herein is described using the simple Ostwald-de Waele expression

$$\mu_{pl}(\dot{\boldsymbol{\gamma}}) = K|\boldsymbol{S}|^{n-1} \tag{1}$$

where $K$ is the consistency coefficient, $|\boldsymbol{S}| = \sqrt{\frac{1}{2}(\boldsymbol{S}:\boldsymbol{S})}$, and $n$ is the power-law index. According to the value of $n$, three categories of power-law fluids are clarified: (1) when $0 < n < 1$, $\mu_{pl}$ decreases with the increase of $|\dot{\boldsymbol{\gamma}}|$, indicating the shear-thinning behavior. A smaller $n$ corresponds to stronger shear thinning. (2) when $n = 1$, $\mu_{pl} = K$ is constant, and the power-law fluid reduces to a Newtonian fluid. In this case, $K$ is equivalent to the Newtonian dynamic viscosity $\mu$. (3) when $n > 1$, $\mu_{pl}$ increases with increasing $|\dot{\boldsymbol{\gamma}}|$, indicating the shear-thickening behavior. A larger n corresponds to stronger shear thickening.

## 2.2. Lattice Boltzmann model

In this work, to simulate droplet impact on solid surfaces, a non-orthogonal multiple-relaxation-time (MRT) pseudopotential lattice Boltzmann model proposed by Li *et al*. [31] is employed owing to its good computational performance while maintaining accuracy. The corresponding MRT lattice Boltzmann equation for the evolution of distribution function is

$$f_\alpha\left(\boldsymbol{r}+\boldsymbol{e}_\alpha\delta t, t+\delta t\right) = f_\alpha\left(\boldsymbol{r},t\right) - \bar{\Lambda}_{\alpha\beta}\left[f_\beta\left(\boldsymbol{r},t\right) - f_\beta^{eq}\left(\boldsymbol{r},t\right)\right] + \delta t\left(\delta_{\alpha\beta} - \frac{\bar{\Lambda}_{\alpha\beta}}{2}\right)S_\beta\left(\boldsymbol{r},t\right) \tag{2}$$

where $f_\alpha\left(\boldsymbol{r},t\right)$ is the density distribution function at position $\boldsymbol{r}$ and time $t$ along the discrete velocity $\boldsymbol{e}_\alpha$, $\delta t$ is the time step, $\bar{\boldsymbol{\Lambda}}_{\alpha\beta}$ is an element of the collision matrix $\bar{\boldsymbol{\Lambda}}$, $\delta_{\alpha\beta}$ is the Kronecker delta, and $S_\beta\left(\boldsymbol{r},t\right)$ is the discrete forcing term. For the three-dimensional problem considered here, the discrete velocities $\boldsymbol{e}_\alpha$ are defined using the D3Q19 velocity model.

Equation (2) is implemented numerically via two substeps, i.e., the collision step and the streaming step. Through a linear transformation matrix $\boldsymbol{M}$ [31], the collision step can be performed in moment space as follows

$$\boldsymbol{m}^* = \boldsymbol{m} - \boldsymbol{\Lambda}\left(\boldsymbol{m} - \boldsymbol{m}^{eq}\right) + \delta t\left(\boldsymbol{I} - \frac{\boldsymbol{\Lambda}}{2}\right)\boldsymbol{S}_F \tag{3}$$

where $\boldsymbol{m}$ and $\boldsymbol{m}^*$ are respectively the moment and post-collision moment vectors, satisfying $\boldsymbol{m} = \boldsymbol{M}\cdot\boldsymbol{f}$ and $\boldsymbol{f} = \boldsymbol{M}^{-1}\boldsymbol{m}$, $\boldsymbol{I}$ is the identity tensor matrix, and $\boldsymbol{\Lambda} = \boldsymbol{M}^{-1}\bar{\boldsymbol{\Lambda}}\boldsymbol{M}$ is the diagonal relaxation matrix in moment space,

$$\boldsymbol{\Lambda} = diag\left(1,1,1,1,s_e,s_v,s_v,s_v,s_v,s_v,s_q,s_q,s_q,s_q,s_q,s_q,s_\pi,s_\pi,s_\pi\right) \tag{4}$$

The equilibrium moment $\boldsymbol{m}^{eq} = \boldsymbol{M}\cdot\boldsymbol{f}^{eq}$ and the forcing moment $\boldsymbol{S}_F = \boldsymbol{M}\cdot\boldsymbol{S}$ in Eq.(3) are given by

$$\begin{aligned}
m^{eq} = [&\rho, \rho u_x, \rho u_y, \rho u_z, \rho + \rho\left|u\right|^2, \rho\left(2u_x^2 - u_y^2 - u_z^2\right), \rho\left(u_y^2 - u_z^2\right), \\
&\rho u_x u_y, \rho u_x u_z, \rho u_y u_z, \rho c_s^2 u_y, \rho c_s^2 u_x, \rho c_s^2 u_z, \rho c_s^2 u_x, \rho c_s^2 u_z, \rho c_s^2 u_y, \\
&\phi + \rho c_s^2\left(u_x^2 + u_y^2\right), \phi + \rho c_s^2\left(u_x^2 + u_z^2\right), \phi + \rho c_s^2\left(u_y^2 + u_z^2\right)]^T
\end{aligned} \tag{5}$$

$$\begin{aligned}
S_F = [&0, F_x, F_y, F_z, 2F\cdot u, 2(2F_x u_x - F_y u_y - F_z u_z), 2(F_y u_y - F_z u_z), \\
&F_x u_y + F_y u_x, F_x u_z + F_z u_x, F_y u_z + F_z u_y, c_s^2 F_y, c_s^2 F_x, c_s^2 F_z, c_s^2 F_x, c_s^2 F_z, \\
&c_s^2 F_y, 2c_s^2(u_x F_x + u_y F_y), 2c_s^2(u_x F_x + u_z F_z), 2c_s^2(u_z F_z + u_y F_y)]^T
\end{aligned} \tag{6}$$

where $\rho$ is the fluid density, $\boldsymbol{u}=(u_x,u_y,u_z)$ and $\boldsymbol{F}=(F_x,F_y,F_z)$ are the fluid velocity and external force acting on the fluid, respectively, $\phi = \rho c_s^4\left(1-1.5|\boldsymbol{u}|^2\right)$, and $c_s$ is the lattice speed of sound. The total external force $\boldsymbol{F}$ comprises the fluid-fluid interaction force $\boldsymbol{F}_m$, fluid-solid interaction force $\boldsymbol{F}_{ads}$, and other body forces $\boldsymbol{F}_b$.

After the post-collision moment $\boldsymbol{m}^*$ is transformed back into velocity space, the streaming step is performed in velocity space as

$$\boldsymbol{f}^* = \boldsymbol{M}^{-1}\boldsymbol{m}^*, \quad f_\alpha\left(\boldsymbol{r}+\boldsymbol{e}_\alpha\delta t, t+\delta t\right) = f_\alpha^*\left(\boldsymbol{r},t\right) \tag{7}$$

The fluid-fluid interaction force $\boldsymbol{F}_m$ is expressed as

$$\boldsymbol{F}_m = -G\psi(\boldsymbol{r})\sum_\alpha \omega_\alpha\psi(\boldsymbol{r}+\boldsymbol{e}_\alpha\delta_t)\boldsymbol{e}_\alpha \tag{8}$$

where $G$ is an adjustable parameter that controlls the strength of the pseudopotential interaction, $\omega_\alpha$ is the weighting coefficient and takes the values as $\omega_{1-6} = 1/6, \omega_{7-18} = 1/12$ in the D3Q19 model, and $\psi\left(r\right)$ is the effective density and expressed in square-root form as

$$\psi(\rho) = \sqrt{\frac{2\left(p_{EOS}-\rho c_s^2\right)}{Gc_s^2}} \tag{9}$$

where $p_{EOS}$ is the gas equation of state. To satisfy the mechanical stability condition, the fifth component of the forcing moment $\boldsymbol{S}_F$ in Eq. (10) is modified based on the thermodynamic consistency as [31]

$$S_{F4} = 2\boldsymbol{F}\cdot\boldsymbol{u} + \frac{6\epsilon\,|\boldsymbol{F}_m|^2}{\psi^2\delta_t\left(s_e^{-1}-0.5\right)} \tag{10}$$

where $\epsilon$ is an adjustable parameter. The thermodynamic equation of state $p_{EOS}$ in Eq. (8) takes the piecewise linear form [32,33]

$$p_{EOS}(\rho) = \begin{cases} \rho\theta_g, & \rho \le \rho_1, \\ \rho_1\theta_g + (\rho-\rho_1)\theta_m, & \rho_1 < \rho \le \rho_2, \\ \rho_1\theta_g + (\rho_2-\rho_1)\theta_m + (\rho-\rho_2)\theta_l, & \rho > \rho_2, \end{cases} \tag{11}$$

where $\theta_g = (\partial p/\partial\rho)_g > 0$, $\theta_l = (\partial p/\partial\rho)_l > 0$, and $\theta_m = (\partial p/\partial\rho)_m < 0$ denote the slopes of $p(\rho)$ in the gas, liquid, and mechanically unstable regions, respectively. The densities $\rho_1$ and $\rho_2$ at the boundaries between these regions are determined based on the mechanical and chemical equilibrium

$$\int_{\rho_g}^{\rho_l} dp = (\rho_l-\rho_g)\theta_g + (\rho_2-\rho_1)\theta_m + (\rho_l-\rho_2)\theta_l = 0, \tag{12}$$

$$\int_{\rho_g}^{\rho_l} \frac{1}{\rho}dp = \log\frac{\rho_l}{\rho_g}\theta_g + \log\frac{\rho_2}{\rho_1}\theta_m + \log\frac{\rho_l}{\rho_2}\theta_l = 0, \tag{13}$$

where $\rho_g$ and $\rho_l$ are the equilibrium coexistence densities of the gas and liquid phases, respectively. The quantities $\theta_g$ and $\theta_l$ are set to be related with the speeds of sound in the gas and liquid phases, which can be used to adjust the equation of state. It is noted that taking $\theta_g$ to be the order of magnitude as $c_s^2$ can suppress the density deviations, while adjusting $|\theta_m|$ can effectively control the interface thickness, and specially, a smaller $|\theta_m|$ produces a wider interface $W$. Along with the above points, the following parameters are used in this work

$$\theta_g = c_s^2 / 2, \ \theta_l = c_s^2, \ \theta_m = -c_s^2 / 40 \tag{14}$$

As indicted in Ref. [33], this configuration can effectively reduce curvature-induced shifts in the coexistence densities while maintaining a relatively large interface thickness.

For the fluid-solid interaction force $F_{ads}$, the improved virtual-density scheme of Li *et al*. [34] is adopted

$$F_{ads} = -G\psi(\boldsymbol{r})\sum_{\alpha} \omega_\alpha \psi(\rho_w(\boldsymbol{r}))\boldsymbol{e}_\alpha \tag{15}$$

where the virtual density $\rho_w(\boldsymbol{r})$ is defined by the following piecewise function

$$\rho_w(\boldsymbol{r}) = \begin{cases} \phi_c \rho_{ave}(\boldsymbol{r}), & \phi_c \geq 1 \\ \rho_{ave}(\boldsymbol{r}) - \Delta\rho, & \Delta\rho \geq 0 \end{cases} \tag{16}$$

Here, $\phi_c$ and $\Delta\rho$ are two parameters used to adjust the contact angle, and their values depend on the prescribed gas and liquid densities and the target contact angle. When the target contact angle is smaller than the neutral contact angle $\theta_s$ (typically close to 90°), $\rho_w(\boldsymbol{r})$ applies to the first expression, and a larger $\phi_c$ yields a smaller contact angle. When the target contact angle exceeds $\theta_s$, $\rho_w(\boldsymbol{r})$ then applies to the second expression, and a larger $\Delta\rho$ yields a larger contact angle. When $\phi_c = 1$ and $\Delta\rho = 0$, the two expressions give $\rho_w(\boldsymbol{r})$ equal to $\rho_{ave}(\boldsymbol{r})$, which corresponds to the neutral contact angle $\theta_s$. To avoid unphysical virtual-density values, the following limiter is also imposed

$$\rho_g \leq \rho_w \leq \rho_l \tag{17}$$

Concretely, if the calculated value satisfies $\rho_w < \rho_g$, it is set as $\rho_w = \rho_g$; if $\rho_w > \rho_l$, it is set as $\rho_w = \rho_l$. This treatment keeps the virtual density between the gas and liquid densities, thereby improving the numerical stability. In addition, $\rho_{ave}(\boldsymbol{r})$ denotes the weighted average density of the fluid nodes surrounding the solid-wall node $\boldsymbol{r}$, which is calculated as

$$\rho_{ave}(\boldsymbol{r}) = \frac{\sum\limits_{\alpha=0}^{18} \omega_\alpha \rho(\boldsymbol{r} + \boldsymbol{e}_\alpha \delta t) s_w(\boldsymbol{r} + \boldsymbol{e}_\alpha \delta t)}{\sum\limits_{\alpha}^{18} \omega_\alpha s_w(\boldsymbol{r} + \boldsymbol{e}_\alpha \delta t)} \tag{18}$$

where $s_w$ is a switch function equal to 1 at fluid nodes and 0 at solid nodes.

The body force $\boldsymbol{F}_b$ is expressed as $\boldsymbol{F}_b = \rho \boldsymbol{g}$, where g is the gravitational acceleration. It is noted that gravity can be neglected when the droplet diameter is much smaller than the capillary length.

The fluid density and velocity are calculated from the moments of distribution functions as

$$\rho = \sum_{\alpha=0}^{18} f_\alpha, \qquad \rho \boldsymbol{u} = \sum_{\alpha=0}^{18} \boldsymbol{e}_\alpha f_\alpha + \frac{\delta t}{2} \boldsymbol{F} \tag{19}$$

The dynamic viscosity $\mu$ is related to the relaxation factor $s_v$ in Eq. (4) through

$$\mu = c_s^2 \rho \left( \frac{1}{s_v} - \frac{1}{2} \right) \delta_t \tag{20}$$

where $c_s = c / \sqrt{3}$, $c = \delta x / \delta t$ is the lattice velocity, and $\delta x$ is the lattice spacing.

Referring to the multiscale expansion analysis presented by Li *et al*. in Ref. [31], the strain-rate tensor $\boldsymbol{S} = \nabla \boldsymbol{u} + \left( \nabla \boldsymbol{u} \right)^T$ in the power-law fluid computations can be derived as follows

$$\boldsymbol{S} = \begin{pmatrix} -2\dfrac{s_e m_4^{(1)} + s_v m_5^{(1)}}{6 c_s^2 \rho} & -\dfrac{s_v m_7^{(1)}}{c_s^2 \rho} & -\dfrac{s_v m_8^{(1)}}{c_s^2 \rho} \\ -\dfrac{s_v m_9^{(1)}}{c_s^2 \rho} & 2\dfrac{s_v m_5^{(1)} - 2 s_e m_4^{(1)} - 3 s_v m_6^{(1)}}{12 c_s^2 \rho} & -\dfrac{s_v m_9^{(1)}}{c_s^2 \rho} \\ -\dfrac{s_v m_8^{(1)}}{c_s^2 \rho} & -\dfrac{s_v m_7^{(1)}}{c_s^2 \rho} & 2\dfrac{s_v m_5^{(1)} - 2 s_e m_4^{(1)} + 3 s_v m_6^{(1)}}{12 c_s^2 \rho} \end{pmatrix} \tag{21}$$

where $m_\alpha^{(1)} \approx m_\alpha - m_\alpha^{eq}$.

## 3. Problem description

As shown schematically in Fig. 1, this study considers the three-dimensional impact of a power-law fluid droplet on a solid substrate. Initially, the droplet is placed at the center of the computational domain. The gas-liquid interface is initialized using a finite-thickness interface model based on Cahn-Hilliard phase-field theory. With the gas and liquid densities ($\rho_g$ and $\rho_l$), the following density distribution is used

$$\rho = \frac{1}{2}(\rho_l + \rho_g) - \frac{1}{2}(\rho_l - \rho_g) \tanh \left( 2 \frac{d_c - R_0}{W} \right) \tag{22}$$

where $d_c$ is the distance from a lattice node to the drops center and $R_0$ is the initial droplet radius. Based on the chemical-potential equilibrium condition in the Cahn-Hilliard theory, the droplet surface at $\boldsymbol{r} = R_0$ is used as the equimolar dividing surface between the gas and liquid phases. A droplet with power-law index $n$ impacts normally along the $z$ direction at an impact velocity $v_0$ onto a flat substrate with a surface contact angle of $\theta_c = 130^\circ$.

In addition to $n$, the Weber number, defined as $We = \rho_l D_0 v_0^2 / \sigma$, where $D_0 = 2R_0$ is the initial droplet diameter and $\sigma$ is the surface tension, is another important dimensionless parameter. The initial impact velocity $v_0$ can be determined from the Weber number. In this study, the ranges of Weber numbers and power-law indexes are $8 \leq We \leq 150$ and $0.4 \leq n \leq 1.6$, respectively. To quantify the maximum extent of spreading after impact, the maximum spreading factor $\beta_{max}$, which is defined as the ratio of the maximum spreading diameter $D_{max}$ on the surface to the initial droplet diameter $D_0$, is evaluated in this work. As mentioned previously, the viscosity $\mu_l$ of the Newtonian droplet at $n=1.0$ is set equal to the consistency coefficient $K$ of the power-law fluid. In this work, the surface tension $\sigma$ is measured by the Laplace equation. A no-slip boundary condition is imposed on the solid substrate in the $xy$ plane, a halfway bounce-back boundary condition is applied at the top boundary in the $z$ direction, and periodic boundary conditions are prescribed at the remaining boundaries.

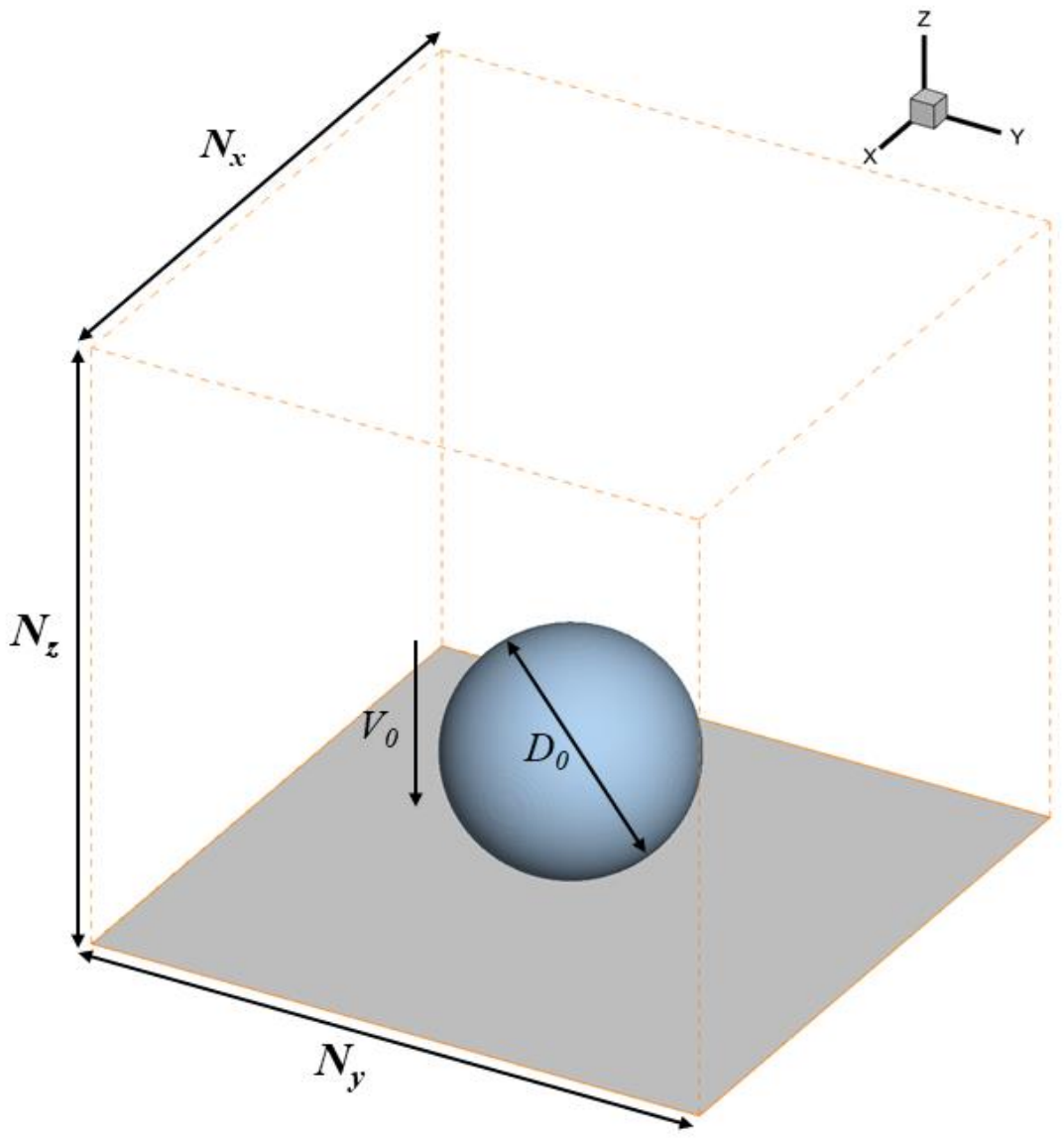

Fig. 1. Schematic of a power-law fluid droplet impacting a hydrophobic flat substrate.

The computational domain has a lattice resolution of $N_x \times N_y \times N_z = 300 \times 300 \times 300$. As for the grid convergence of the numerical method, it will be examined and shown later. Table 1 summarizes the main physical properties of the gas and liquid phases and the flat substrate used in the calculations. All calculated physical quantities are expressed in lattice units (lu), and the results are presented in dimensionless form to facilitate consistent comparisons. Accordingly, the inertial-capillary time $t_{ic} = \sqrt{\rho_l R_0^3 / \sigma}$ is selected as the characteristic time while the initial droplet diameter $D_0$ as the characteristic length, and dimensionless quantities are denoted by a superscript *.

Table 1. Physical parameters and properties in the simulations.

| Parameter | Symbol | Value |
| --- | --- | --- |
| Initial droplet radius | $R_0$ | 55 |
| Contact angle | $\theta_c$ | 130° |
| Droplet density | $\rho_l$ | 1.0 |
| Dynamic viscosity of the Newtonian droplet | $\mu_l$ | 0.048821 |
| Consistency coefficient of the power-law droplet | $K$ | $K = \mu_l = 0.048821$ |
| Gas density | $\rho_g$ | 0.001205 |
| Gas dynamic viscosity | $\mu_g$ | 0.000941 |

## 4. Model validation

To validate the above lattice Boltzmann model for power-law droplet impact, Tanner's law [35] for droplet spreading on a flat substrate is first examined. For a Newtonian droplet completely wetting a solid surface, Tanner's law states that the spreading diameter follows the same temporal evolution over a certain interval of the spreading process [35]. This is because the fluid inertia dominates during that interval, and further makes the droplet spreading insensitive to variations from surface wettability and fluid properties. For power-law droplets completely wetting a flat substrate, Starov *et al*. [36] subsequently verified that the spreading behavior is similar to that of Newtonian droplets and also follows the power-law form as Tanner's law, which is expressed as

$$R_s = \lambda t^m \tag{23}$$

where $R_s$ is the spreading radius, $\lambda$ is a fitting parameter, $t$ is the spreading time in lattice units, and $m$ is the spreading exponent. For three-dimensional power-law droplets, the theoretical spreading exponent is given by $m = n/(3n + 7)$. Four cases are selected for validation, namely, shear-thinning fluids with $n=0.8$ and 0.9 and shear-thickening fluids with $n=1.1$ and 1.2. Simulations are conducted in a domain containing $N_x \times N_y \times N_z = 220 \times 220 \times 220$ lattice cells with fully periodic boundary conditions. The liquid density is set to $\rho_l = 1$, the gas-to-liquid density ratio is $\rho_g / \rho_l = 1/830$, and the gas-to-liquid kinematic viscosity ratio is $\nu_g / \nu_l = 16$, resulting in a gas-to-liquid dynamic viscosity ratio of $\mu_g / \mu_l = 1/50$. Initially, a droplet with radius $R_0=30$ is placed at lattice position $(110,110,30)$ and begins to spread on a solid substrate. Fig. 2 presents the computed spreading radius $R_s$ as a function of time $t$ for different power-law indices $n$. To examine whether droplet spreading follows the power-law form as Tanner's law, the fitted relationship between $R_s$ and $t$ is presented on double logarithmic axes. It can be observed that the fitted results for all power-law droplets exhibit approximately linear trends on double logarithmic axes, indicating that the spreading radius follows a power-law relationship with time. In addition, the numerical results for $R_s$ as a function of $t$ appear nearly identical because the selected power-law indices are close to each other. However, slight differences between the fitted lines for different power-law indices can still be observed in the inset for the time interval [102, 107]. Furthermore, the fitted spreading exponent $m$ increases monotonically with increasing power-law index $n$, which is qualitatively consistent with the theoretical prediction. These results demonstrate that the present method can reproduce the power-law spreading behavior of non-Newtonian droplets and capture the qualitative dependence of the spreading exponent $m$ on the power-law index $n$ [36].

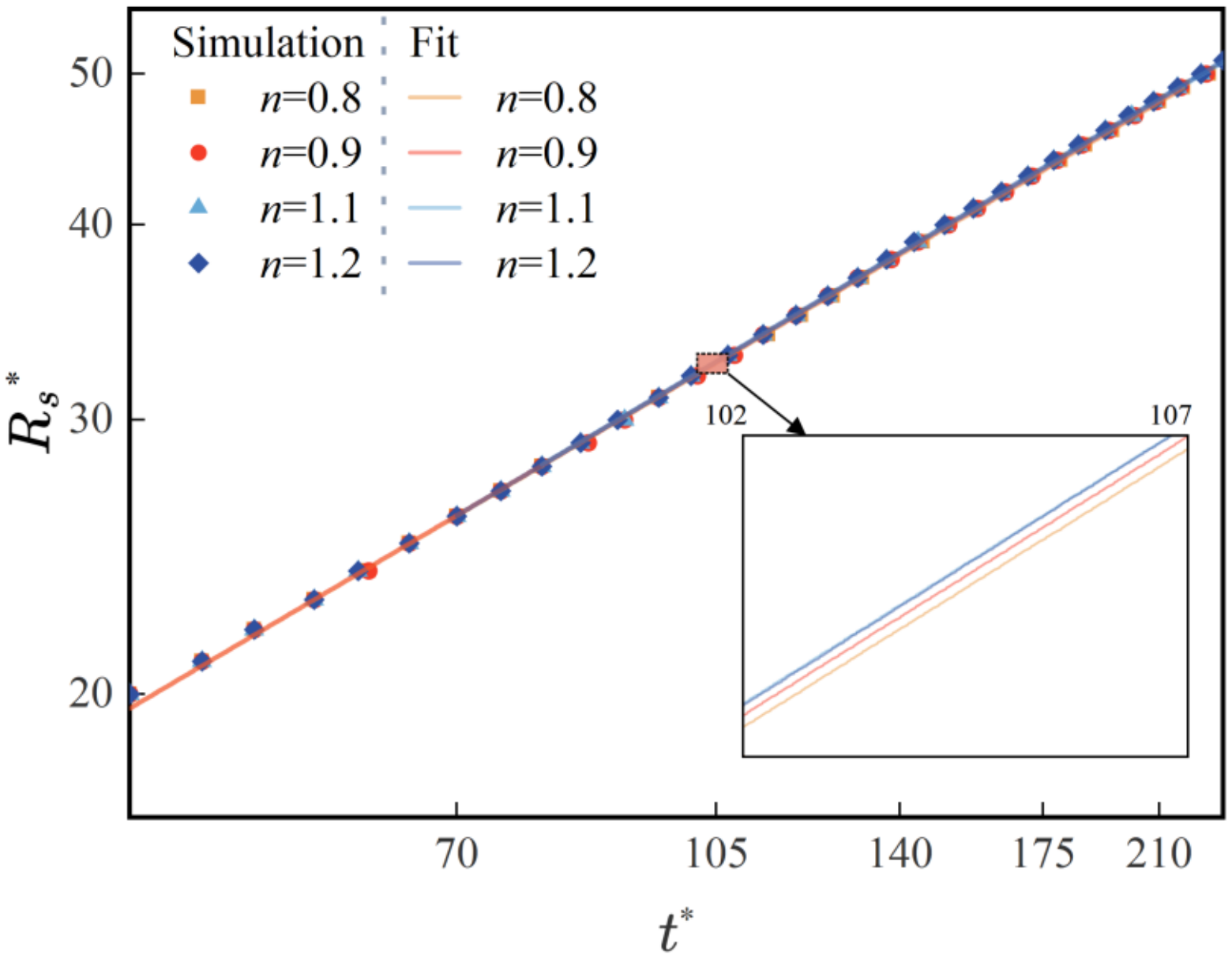

Fig. 2. Variation of the spreading radius $R_s$ with time $t$ for different $n$. A linear trend between $R_s$ and $t$ is clearly observed on a logarithmic plot.

The second validation case concerns the impact of a shear-thinning droplet on a flat substrate. The computational parameters follow the experimental conditions of German and Bertola [37]: a power-law index of $n = 0.4$, a substrate contact angle of $\theta_c = 95^\circ$, and a Weber number of $We = 3$. As noted above, the time is nondimensionalized as $t^* = t/(\rho_l R_0^3 / \sigma)^{0.5}$ to facilitate the comparison. Fig. 3 presents the numerical results obtained by the present lattice Boltzmann model and the experimental observations [37]. The present simulations accurately capture the principal morphological evolution and spreading characteristics observed experimentally, including the initial impact, inertial spreading, and maximum spreading processes. In addition, the dimensionless times associated with these stages show good quantitative agreement with the experiments. This consistency demonstrates the reliability of the numerical model for investigating the impact dynamics of power-law droplets.

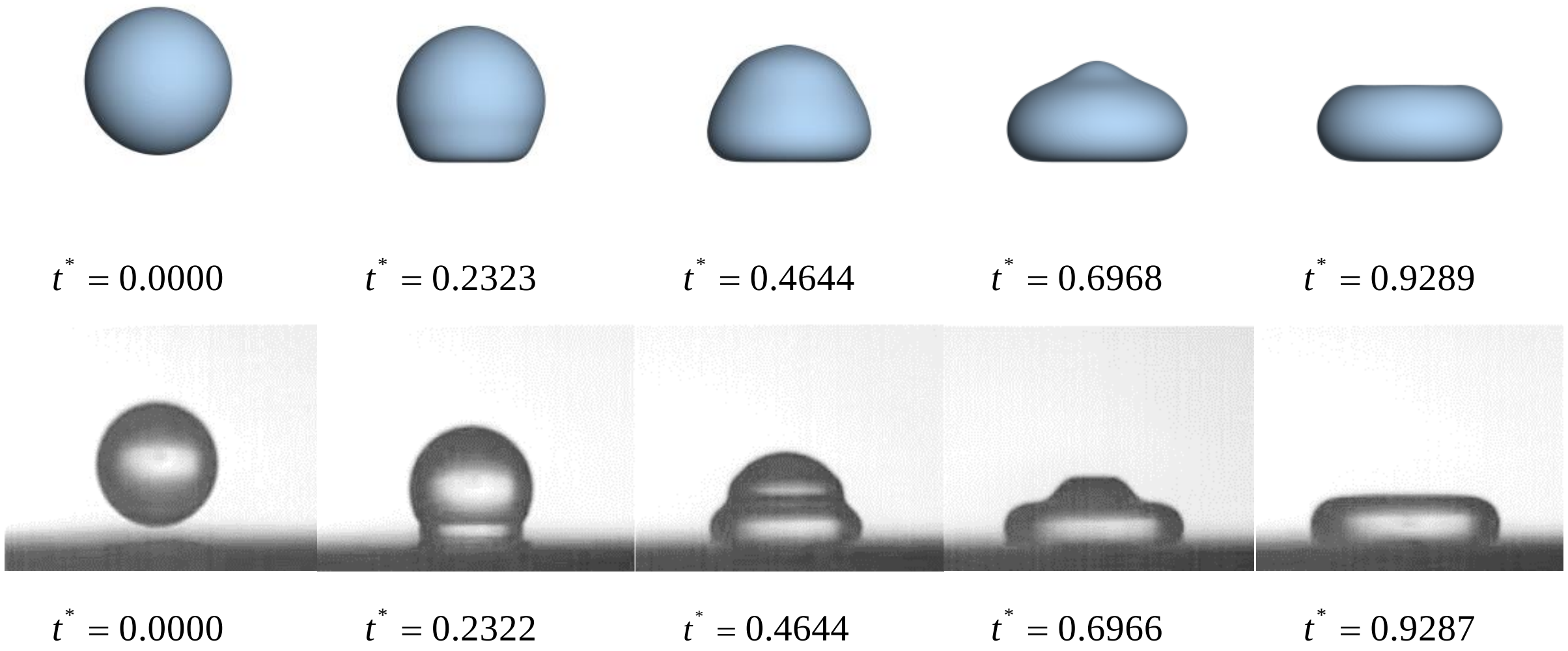

Fig. 3. Comparison of droplet morphologies between the LBM simulations and German's experiments [37] during shear-thinning droplet impact on a hydrophobic substrate. X0125 xanthan gum solution is used in the simulations, with power-law model parameters $K$=0.208Pa $s^n$ and $n$=0.4. The Weber number $We$=3 and substrate wettability with $\theta_c = 95^\circ$ are used in the comparison.

Finally, the grid independence study is performed for the lattice Boltzmann simulations. Three grid resolutions, $N_x \times N_y \times N_z = 200 \times 200 \times 200$, $300 \times 300 \times 300$ and $360 \times 360 \times 360$ are used to simulate the spreading of shear-thinning ($n$=0.5), Newtonian ($n$=1.0), and shear-thickening ($n$=1.5) droplets on a spherical surface. Initially, a stationary droplet with radius $R_0$=7/32 $N_x$ is placed on a solid sphere with radius $N_x$ /4. The fluid density and viscosity retain the values specified above, and the contact-angle control parameter is set to $\Delta\rho = 0.0445$. All the simulations are advanced to $2 \times 10^5 \delta t$ to ensure that the droplet spreading reaches a steady state. The maximum spreading factor $\beta_{max}$ and contact angle $\theta_c$ are recorded for quantitative comparison. Table 2 lists the results computed under the three grid resolutions. As can be seen, $\beta_{max}$ and $\theta_c$ obtained on $N_x \times N_y \times N_z = 300 \times 300 \times 300$ are very close to those on $N_x \times N_y \times N_z = 360 \times 360 \times 360$ ,with an average deviation below 2.75%, whereas the $N_x \times N_y \times N_z = 200 \times 200 \times 200$ grid produces appreciable deviations. This quantitative comparison demonstrates the grid independence of the numerical model. Furthermore, to balances the computational accuracy and efficiency, the grid of $N_x \times N_y \times N_z = 300 \times 300 \times 300$ is used in subsequent simulations.

Table 2. Maximum spreading factor $\beta_{\text{max}}$ and contact angle $\theta_c$ at different grid resolutions.

| | $n = 0.5$ | | $n = 1.0$ | | $n = 1.5$ | |
| --- | --- | --- | --- | --- | --- | --- |
| Grid resolution | $\beta_{max}$ | $\theta_c$ (°) | $\beta_{max}$ | $\theta_c$ (°) | $\beta_{max}$ | $\theta_c$ (°) |
| $200 \times 200 \times 200$ | 0.354286 | 146 | 0.354286 | 145 | 0.354286 | 144 |
| $300 \times 300 \times 300$ | 0.434286 | 139 | 0.495238 | 139 | 0.495238 | 139 |
| $360 \times 360 \times 360$ | 0.450794 | 142 | 0.488889 | 136 | 0.488889 | 136 |

# 5. Results and discussion

This section investigates the impact of power-law droplets on a flat substrate, systematically examining the effects of the power-law index ($n$) and Weber number ($We$) on impact dynamics and mode transitions. The numerical results will be compared with the Newtonian case ($n = 1$). In addition to spreading, retraction, and bouncing on the substrate, satellite droplet formation at higher Weber numbers is discussed. Based on the impact dynamics, an $n$-$We$ impact mode map is constructed, and fitted correlations are provided for predicting the transition boundaries.

## 5.1. Impact modes and dynamical characteristics

Extensive simulations are performed for droplet impact on a flat substrate over the ranges of $8 \leq We \leq 150$ and $0.4 \leq n \leq 1.6$. The numerical results are summarized and analyzed to classify the impact behavior with revealing three typical outcomes. Fig. 4 presents the morphological evolution of three power-law droplets with $n=0.6$, 1.4 and 1.0 at $We=12$. After approaching the wall, all the three cases of droplets first deform vertically under impact inertia. As the droplets spread laterally, their bottom regions are compressed and the liquid subsequently accelerates along the wall. During this process, the initial kinetic energy is progressively converted into surface energy and dissipated through internal viscous flows. When the droplet reaches the maximum spreading, as reported by Vatsal Sanjay [38], the motion of its mass center is accompanied by a substantial decrease in the kinetic energy of the internal fluid. Thereafter, the capillary restoration due to surface tension becomes the primary driving mechanism for retraction. As shown in Fig. 4(c), the curvature of the peripheral liquid increases after the maximum spreading, and the capillary retraction causes the liquid to converge toward the center. The main differences between impact modes gradually emerge during this process. Previous studies commonly classify the droplet impact into deposition and bouncing modes according to whether the droplet contacts the solid substrate and its final state of motion [39]. The droplet bouncing is further divided into contact bouncing, involving liquid-solid contact, and non-contact bouncing, in which a continuous air film supports the droplet without direct solid contact [39]. In addition, studies of air-film-mediated non-contact bouncing have shown that when the air film remains continuous throughout the impact and retraction processes, the droplet reverses its motion and departs from the wall without directly contacting the substrate [40]. If the air film ruptures during impact, the droplet instead undergoes the contact and wetting behavior, followed by the deposition or contact bouncing [41]. Following these previous classifications, this study terms the three impact behaviors exhibited in Fig. 4 as deposition after contact (adhesion) (Mode I), air-film-mediated non-contact bouncing (Mode II) and contact bouncing (Mode III). As will be analyzed below, these modes differ not only in whether the droplet ultimately leaves the substrate but also in whether the near-wall air film persists, whether a liquid-solid connection forms, and whether that connection subsequently disappears during retraction [42]. The results at $We=12$ are taken and presented in Fig. 4 because the three power-law droplets span all the three modes in this case. The impact characteristics are subsequently analyzed on the basis of the near-wall density field and final droplet motion.

I

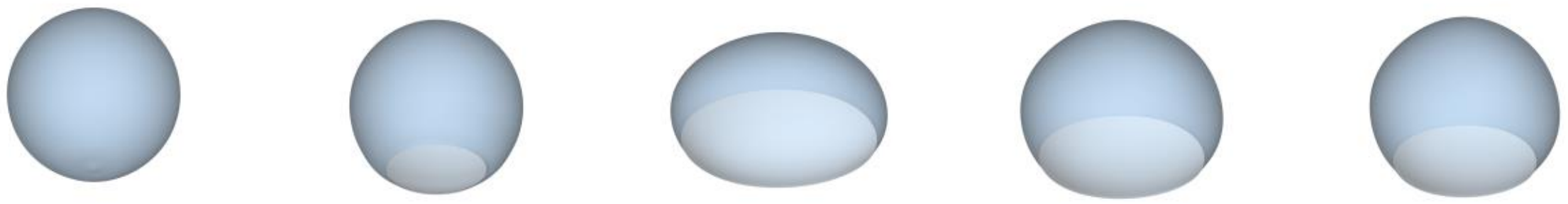

（a）$t^* = 0.071$ （b）$t^* = 0.141$ （c）$t^* = 0.632$ （d）$t^* = 2.877$ （e）$t^* = 7.016$

II

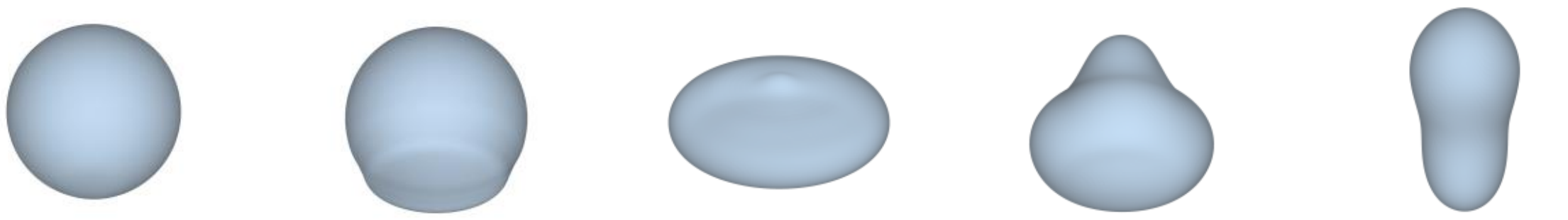

（a）$t^* = 0.141$ （b）$t^* = 0.282$ （c）$t^* = 0.776$ （d）$t^* = 1.834$ （e）$t^* = 2.751$

III

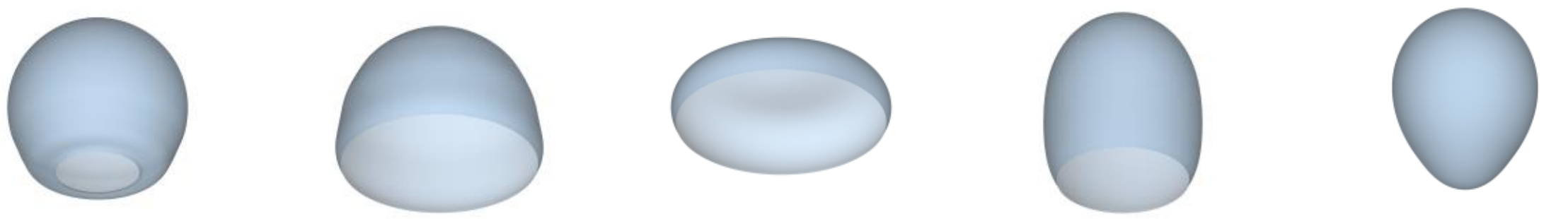

（a）$t^* = 0.066$ （b）$t^* = 0.132$ （c）$t^* = 0.526$ （c）$t^* = 1.184$ （d）$t^* = 2.171$

Fig. 4. Time sequences of the three impact modes: I, deposition after contact; II, air-film-mediated non-contact bouncing; and III, contact bouncing. Each sequence includes the impact, spreading, maximum spreading, retraction and the final state. From top to bottom, the cases correspond to $n = 0.6$, 1.4 and 1.0 at a $We=12$.

For Mode I, the three-dimensional morphological evolution in Fig. 4 shows that the droplet bottom undergoes the inertial compression during early impact, squeezing out the gas layer above the substrate. The droplet with $n=0.6$ then spreads along the substrate under liquid-solid interactions. After the maximum spreading, the surface tension drives the peripheral liquid toward the center, while the liquid viscosity continuously reduces the kinetic energy during retraction. Although the droplet can recover a relatively compact and bead-like shape during further retraction, as shown in panel (d) at $t^*=2.877$, the wetted region does not disappear completely, and a stable or quasi-stable adhered state is ultimately established, as shown in panel (e) at $t^*=7.016$. It is noticed that such outcomes, in which the contact and wetting occur and liquid subsequently remains on the wall, is classified as deposition in previous studies on the droplet adhesion [8]. Accordingly, the droplet impact followed by adhesion without bouncing over a sufficiently long period following impact is termed as Mode I herein, namely, deposition after contact (Fig. 4 I). Sanjay *et al.* previously pointed out that the competition between viscous stresses and capillary restoration influences the final bouncing outcome [43]. Therefore, the mode of deposition after contact does not imply an absence of capillary retraction, and rather, the retraction is insufficient to complete a bounce. Under the conditions considered here, Mode I occurs only in the shear-thinning region and is more concentrated in the strongly shear-thinning region at lower $n$.

For Mode II, Fig. 4 II shows an extremely thin air film between the droplet bottom and the solid surface during impact, after which the droplet ($n=1.4$) spreads while suspended and ultimately bounces off the surface. Compared with Mode I, this air film weakens the interaction between the droplet and the substrate, which leaves more kinetic energy available for retraction and departure. For the air-film-mediated bouncing, previous studies have shown that a continuous air film provides the gas cushioning and momentum transfer, and it prevents direct contact with the surface throughout bouncing and allowing the entire droplet to leave the substrate after retraction [40,44]. For the observations shown in Fig. 4 II, the present bouncing with the gas film while separating the droplet from the solid substrate is termed as air-film-mediated non-contact bouncing. The distinguishing feature is not simply whether the droplet bounces, but whether the gas cushion remains continuous throughout bouncing and whether a complete liquid-solid connection is absent.

Fig. 4 III shows that the central part of the droplet ($n=1.0$) begins to contact the substrate during early impact, followed by compression of the droplet bottom and expulsion of the near-wall gas. Unlike Mode I and Mode II, however, the gas layer ruptures as the inertial compression intensifies, and the droplet wets the substrate to form a liquid-solid connection. No continuous gas layer is present during impact, and the liquid directly wets the substrate such that the wetted region continues to expand. After the maximum spreading, the wetted region progressively contracts as the droplet retracts until the liquid-solid connection disappears and the droplet departs from the substrate to complete the bounce. Previous studies term this outcome, in which the contact and wetting are followed by the departure of the entire droplet, as contact bouncing [45]. Accordingly, as shown in Fig. 4 III, the present bouncing that involves wetting between the droplet and solid surface is termed as contact bouncing (Mode III). Noteworthily, although Mode II and Mode III both end with the droplet bouncing away from the substrate, they follow different near-wall evolution paths.

The temporal evolution of the spreading factor $\beta$, which is defined by $\beta = D/D_0$ with the spreading diameter $D$, is investigated during the power-law droplet impacting on the substrate. As illustrated in Fig. 5, the spreading diameter exhibits a pronounced dependence on the power-law index during the droplet spreading. With the increase of $n$, the power-law droplet exhibits more rapid spreading during the early stage. The shear-thickening droplet ($n=1.4$) and the shear-thinning droplet ($n=0.6$) reach the maximum spreading extent earlier but attains a smaller maximum spreading factor than the Newtonian droplet ($n=1.0$). These results suggest that the influence of the power-law index on droplet spreading is stage-dependent, with faster initial spreading not necessarily leading to a larger maximum spreading extent. Such behavior may be associated with, as mentioned above, the spatiotemporal variations in local shear rate and apparent viscosity, as well as the evolution of near-wall flow and contact conditions. Following maximum spreading, the spreading factor $\beta$ begins to decrease, indicating the onset of droplet retraction. Consistent with the impact behaviors analyzed in Fig. 5, the spreading factor $\beta$ for $n=1.4$ reduces to zero, as does that for $n=1$. This provides further evidence of eventual droplet rebound in both Mode II and Mode III. During retraction, the spreading factor $\beta$ decreases relatively steadily in Mode III, whereas that in Mode II decreases at a varying rate but exhibits a faster overall decline. The shorter impact duration in Mode II is associated with both an earlier onset of retraction and a shorter duration of the subsequent decline in the spreading factor. This difference is partly attributed to the fact that in Mode II, the intervening air film allows the droplet to retract without the contraction of a wetted region or the elimination of liquid-solid connections required in Mode III. By contrast, as shown in Fig. 5, the spreading factor $\beta$ in Mode I decreases slowly over an extended period without reaching zero. Interestingly, although the shear-thinning droplet attains the smallest maximum spreading factor, its spreading factor subsequently exceeds those in Modes II and III. This reversal in the relative magnitudes of the spreading factors indicates that the extent of maximum spreading does not necessarily reflect the subsequent retraction capability. The distinct retraction behavior of Mode I may arise from the combined effects of local rheological responses and persistent liquid-solid contact, consistent with the preceding analysis based on Fig. 4. These results suggest that the power-law index influences not only the extent of droplet spreading but also the subsequent capillary-driven retraction and eventual detachment through its effects on local apparent viscosity and near-wall contact evolution.

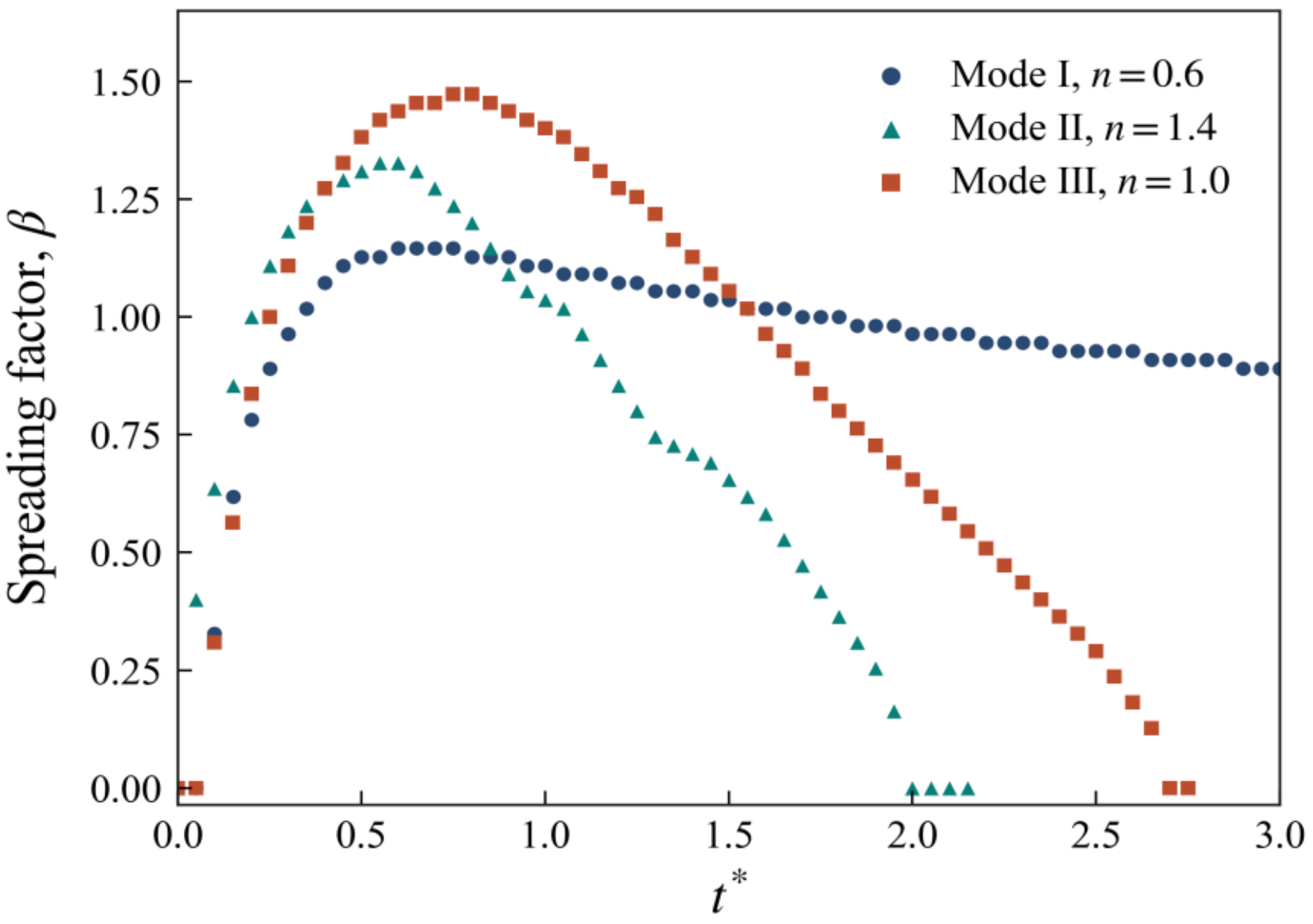

Fig. 5. Time evolution of the spreading factor for the three impact modes at $We$=12.

The above three modes share similar impact and early inertial spreading processes but follow different paths in the near-wall gas evolution and retraction after maximum spreading. Specifically, whether the air film remains continuous determines whether the droplet undergoes the air-film-mediated non-contact bouncing or forms a liquid-solid connection. Once a liquid-solid connection is formed, the competition between capillary retraction and viscous dissipation determines whether the contact bouncing or deposition after contact (adhesion) occurs. Thus, the three modes can be interpreted within a common framework governed jointly by the occurrence of liquid-solid contact and the reversibility of the resulting connection. The following sections further examine how the power-law index and Weber number affect the local apparent viscosity, impact compression and retraction, thereby inducing the transitions between the three impact modes.

## 5.2. Effect of the power-law index

### 5.2.1. Impact mode transitions

The important influence of the power-law index on droplet impact behavior on a solid surface has been exposed above. To examine its role in the impact mode transitions, numerical simulations are performed at $We$=12 for different power-law indices ($0.4 \leq n \leq 1.6$), and the corresponding modes are recorded. It is found that all impacts exhibit Mode I when $n \leq 0.8$ and Mode III when $n$=0.9~1.0, while Mode II occurs once $n \geq 1.1$. As an illustration, Fig. 6 presents the cross-sectional views of the morphological evolution for $n$=0.8, 1.0, and 1.1. For the case of $n$=0.8, corresponding to a shear-thinning droplet, it is seen that the droplet directly contacts the surface and rapidly forms a liquid-solid connection between $t^*=0.071$ and $t^*=0.141$. Subsequently, the droplet spreads slowly to form a wetted region, which progressively shrinks under capillary retraction. However, the droplet ultimately fails to detach and exhibits adhesion in Mode I. When $n$ increases to 1.0, the early impact morphology resembles that morphology at $n=0.8$. Comparison of the maximum-spreading morphologies in Fig. 6(d) shows that the Newtonian droplet at $n=1.0$ deforms more strongly during spreading than the droplet at $n=0.8$ and subsequently leaves the wall through contact bouncing. This is because the droplet impact and retraction for $n < 1.0$ are influenced by the effect of shear thinning, namely, variations in shear rate affect the apparent viscosity. The high zero-shear viscosity leads to more pronounced viscous dissipation during spreading, which consumes most of the initial kinetic energy. Therefore, the droplet is unable to fully retract against adhesion at the solid-liquid interface and is more likely to remain attached. Noteworthily, Cai *et al*. also found that decreasing the power-law index enhances energy dissipation in shear-thinning droplets and suppresses bouncing, making this trend more pronounced [46]. This comparison demonstrates that, even when droplets undergo the same liquid-solid contact and substrate wetting, their subsequent retraction and departure can differ substantially with the power-law index.

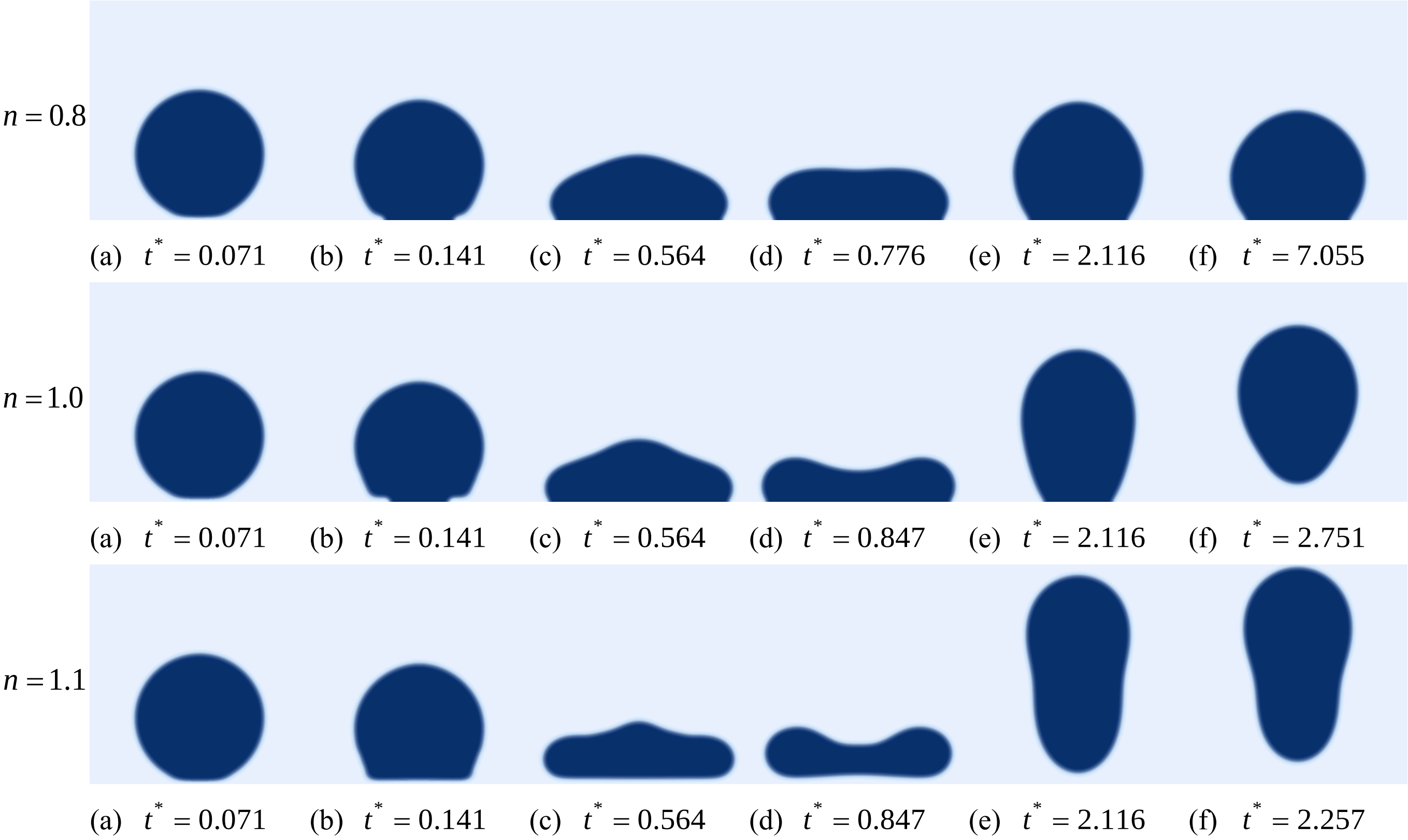

Fig. 6. Morphological evolution of droplet impact on flat substrate at $We = 12$ for different power-law indices: $n = 0.8$ (top), $n=1.0$ (middle) and $n=1.1$ (bottom).

As $n$ further increases to 1.1, a marked change occurs in the near-wall evolution. Fig. 6 shows a clearly visible gas gap between the droplet bottom and the substrate throughout the motion from $t^*=0.071$ to $t^*=2.257$, with no wetted portion of the surface. The droplet ultimately leaves the substrate through air-film-mediated non-contact bouncing, corresponding to Mode II. Comparison of $n=1.0$ and $n=1.1$ shows that although both droplets bounce, their near-wall evolution differs markedly. The Newtonian droplet at $n=1.0$ undergoes formation and disappearance of liquid-solid contact, whereas the shear-thickening droplet at the adjacent value $n=1.1$ remains separated from the substrate by a gas layer throughout the process. Thus, changing the power-law index affects not only whether droplet bouncing occurs but also the contact state between the droplet and substrate, leading to different departure paths.

The numerical simulations reveal that droplets with $n=0.8$ and $n=1.1$ attain nearly identical maximum spreading factors (approximately 1.35). However, as shown in Fig. 6, their centroid trajectories differ markedly during retraction. After an initial decline, the dimensionless centroid height $z_c/D_0$ begins to rise at $t^*=0.615$ for $n=1.1$, whereas the corresponding onset times are $t^*=0.742$ and 0.759 for $n=0.8$ and 1.0, respectively. Following these turning points, the centroid height increases most rapidly for $n=1.1$, followed by $n=1.0$, while a much slower increase is observed for $n=0.8$. As retraction proceeds, the centroid height for $n=0.8$ gradually levels off at approximately 0.44, whereas those for $n=1.0$ and $n=1.1$ continue to increase, with the latter exhibiting a substantially higher rate of ascent. These contrasting trends are consistent with the distinct impact outcomes, namely, deposition for $n=0.8$ and rebound for $n=1.0$ and $n=1.1$. Notably, the pronounced difference in centroid motion between $n=0.8$ and $n=1.1$, despite their comparable maximum spreading factors, indicates that the maximum spreading alone is insufficient to characterize the subsequent retraction dynamics and eventual impact outcomes.

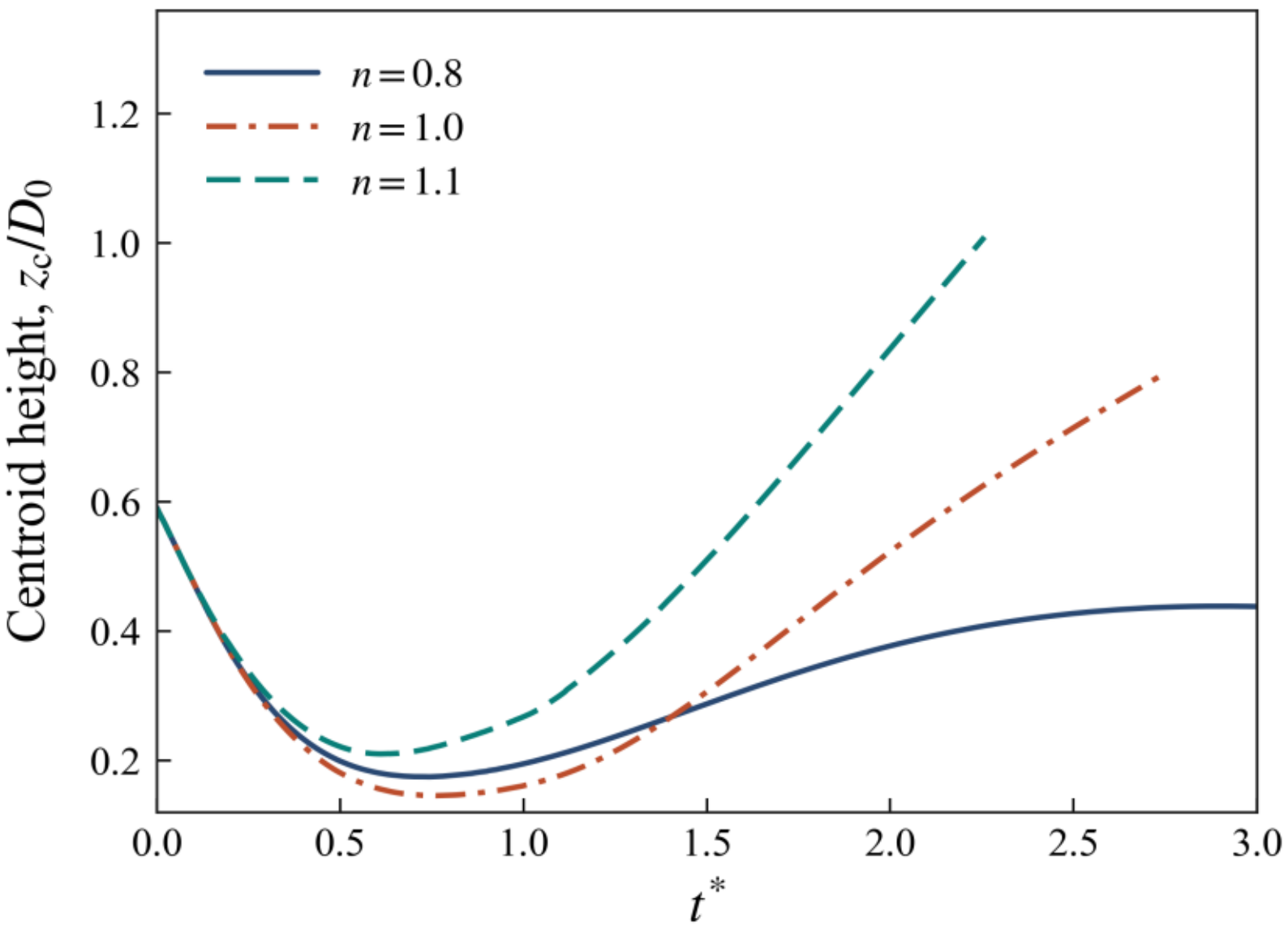

Fig. 7. Time evolution of the normalized droplet centroid height at $We = 12$ for $n = 0.8$, 1.0 and 1.1.

For shear-thickening droplets with $n > 1$, the high-shear impact region has a higher apparent viscosity and thus stronger local viscous resistance. Given the low zero-shear viscosity, the local increase in viscous resistance effectively suppresses rapid deformation at the droplet bottom and slows both near-wall radial liquid motion and outward gas drainage beneath the droplet. Meanwhile, the radial drainage of the gas is constrained by the gap between the droplet and solid surface, and the local pressure cushions the droplet as it continues to approach the substrate. At low $We$, increasing $n$ makes the gas region beneath the droplet more likely to persist during impact and spreading. This mechanism maintains gas separation from the surface and ultimately enables air-film-mediated non-contact bouncing. During droplet retraction, the internal shear rate decreases because of energy dissipation. Moreover, a larger power-law index produces a greater decrease in apparent viscosity, which allows faster retraction and accelerates the subsequent lift of the entire droplet.

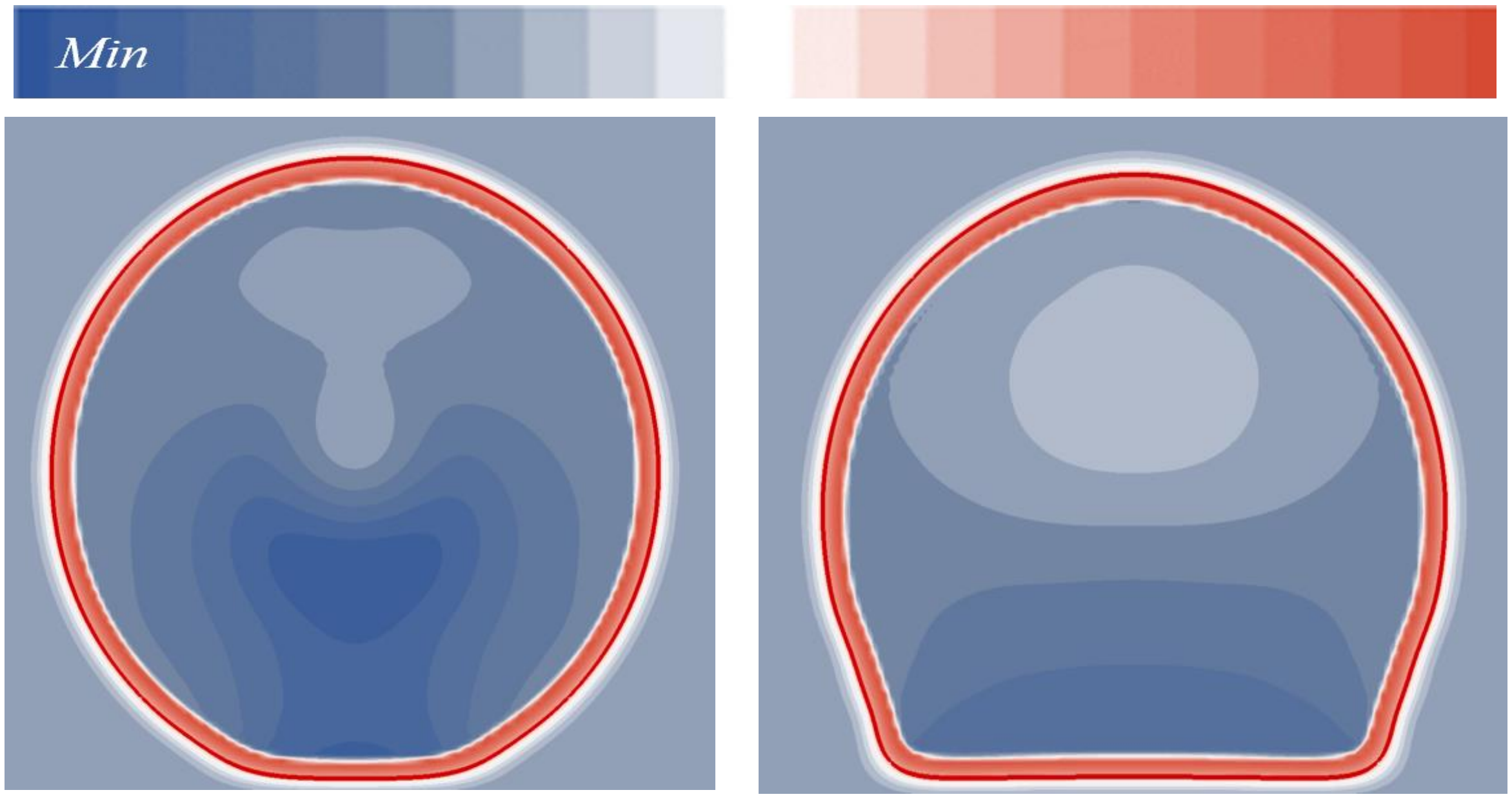

(a) $t^*$=0.071

(b) $t^*$=0.141

Fig. 8. Pressure distributions around the droplet at $t^*$ = 0.071 and $t^*$ = 0.141 for $n$ = 1.1 and $We$ = 12.

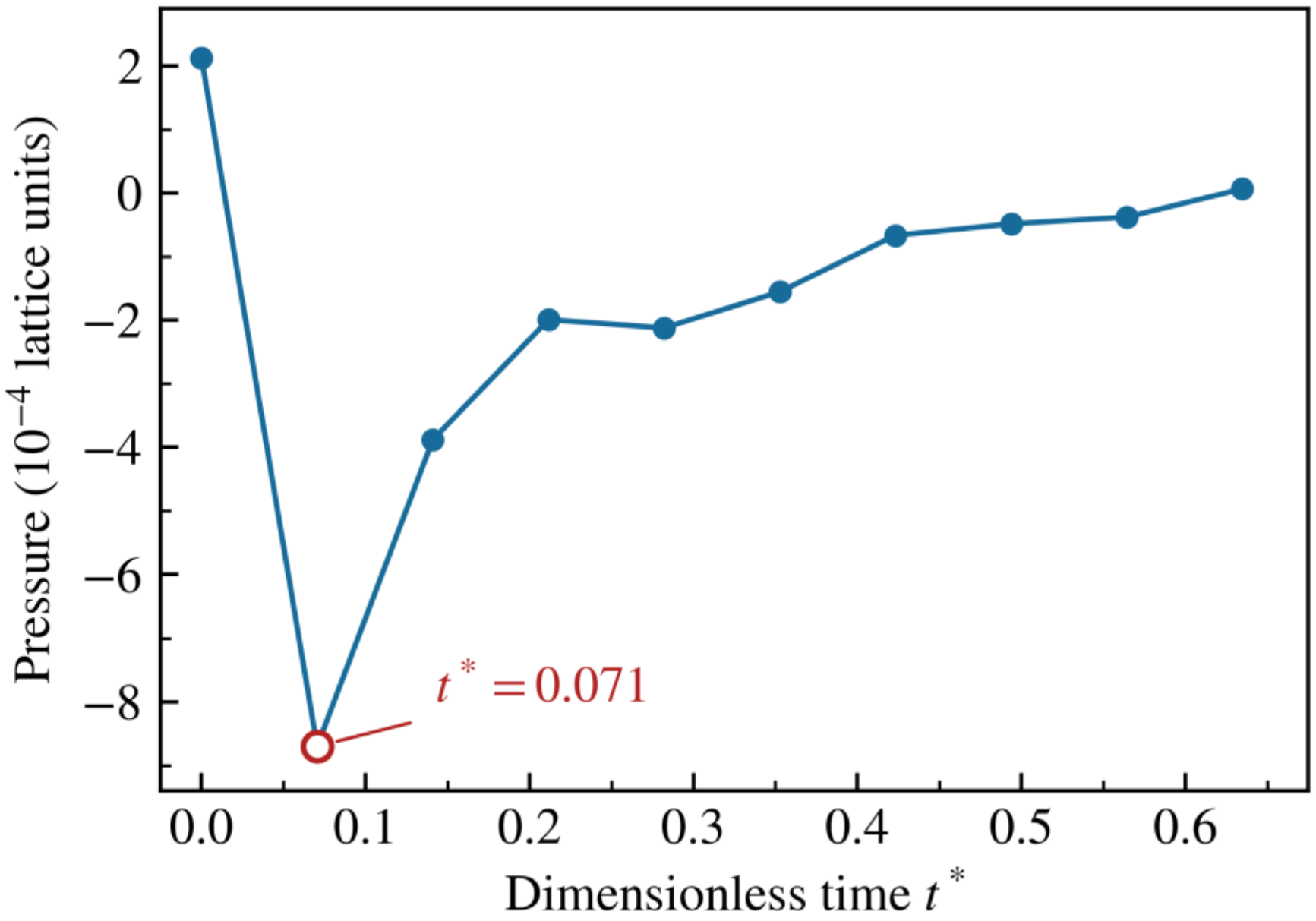

Fig. 9. Pressure variation at the node immediately above the substrate center for $n$ = 1.1 and $We$ = 12. The time point $t*$=0.071corresponds to the turning point in the pressure variation.

To analyze the influence of the power-law index on gas-cushion stability, the pressure distribution (Fig. 8) and the temporal variations of pressure immediately above the substrate center (Fig. 9) are examined for $n$=1.1 and $We$=12. As shown in Fig. 8, the droplet has not yet impacted the surface before $t^*$ = 0.071, and the space above the substrate center is progressively compressed during this process. At $t^*$=0.071, the droplet begins to deform, and the gas beneath it in the narrow gap is rapidly squeezed and expelled radially (see Fig. 8(a)). Correspondingly as shown in Fig. 9, the pressure then rises sharply because the confined gas creates a localized high-pressure region that supports and cushions the droplet [47,48]. When the gas drainage is slower than the droplet spreading, some gases cannot escape in time, and as seen from Fig. 8(b) at $t^*=0.141$, continuous gas separation is maintained below the impacting droplet [49]. This evidential result suggests that at larger $n$, the higher apparent viscosity in high-shear regions suppresses deformation at the droplet bottom and near-wall radial flow, and further slows gas drainage and provides conditions that favor air-film persistence.

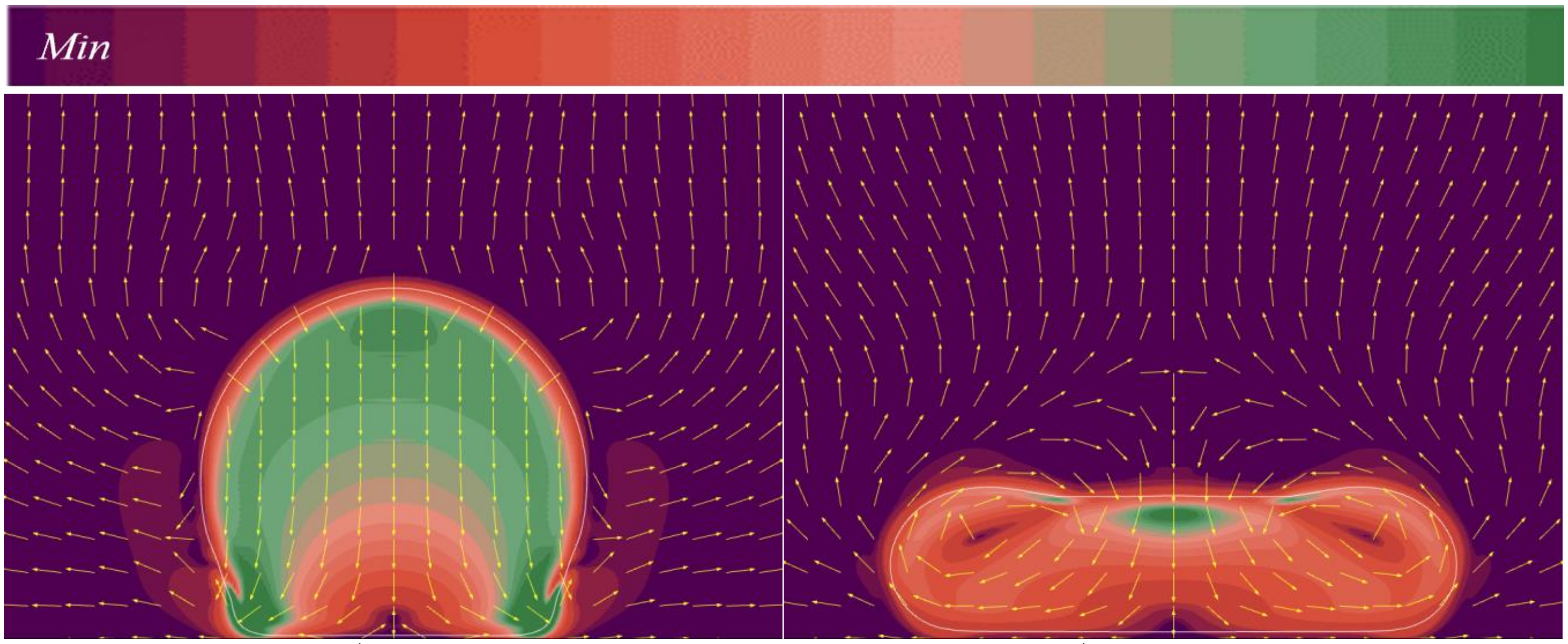

(a) $t^*=0.141$

(b) $t^*=0.635$

Fig. 10. Time sequence of the kinetic energy field and velocity vector plots of the droplet for $n = 1.1$ and $We = 12$.

Fig. 10 further presents the temporal evolution of kinetic energy and the velocity vector plots. Returning to Fig. 8 and Fig. 10 (a), the droplet is compressed during impact on the solid surface, and a sharp rise is observed in the pressure curve at the center of its bottom. As time advances to $t^*=0.141$, the gas pressure decelerates and deforms the droplet bottom, progressively converting vertical momentum into lateral momentum. The droplet has reached maximum spreading at $t^*=0.635$, and as exhibited in Fig. 10 (b), an increase in kinetic energy occurs near the droplet top, which is resulted from the conversion of surface energy under surface tension during retraction. Subsequent to this process, the peripheral liquid begins to flow back toward the center along the solid surface, after which the droplet motion changes from inward contraction to vertical motion and ultimately bouncing. Because no liquid-solid connection forms throughout this process, the droplet does not need to undergo contraction of a wetted region or disappearance of a liquid-solid connection, giving a more direct retraction path. Thus, the power-law index $n$ influences air-film-mediated non-contact bouncing throughout impact compression, gas drainage, and subsequent retraction.

### 5.2.2. Apparent viscosity distribution and retraction morphology

The above analysis of impact mode shows that power-law droplets with different $n$ leave the substrate through particular bouncing paths. However, further simulations reveal marked differences in morphology during motion even within the same impact mode. To examine this behavior, cases exhibiting air-film-mediated non-contact bouncing at low $We=8$ are selected to analyze the apparent viscosity distribution, internal mass redistribution, and retraction morphology under different $n$ ranging within $0.8 \leq n \leq 1.6$.

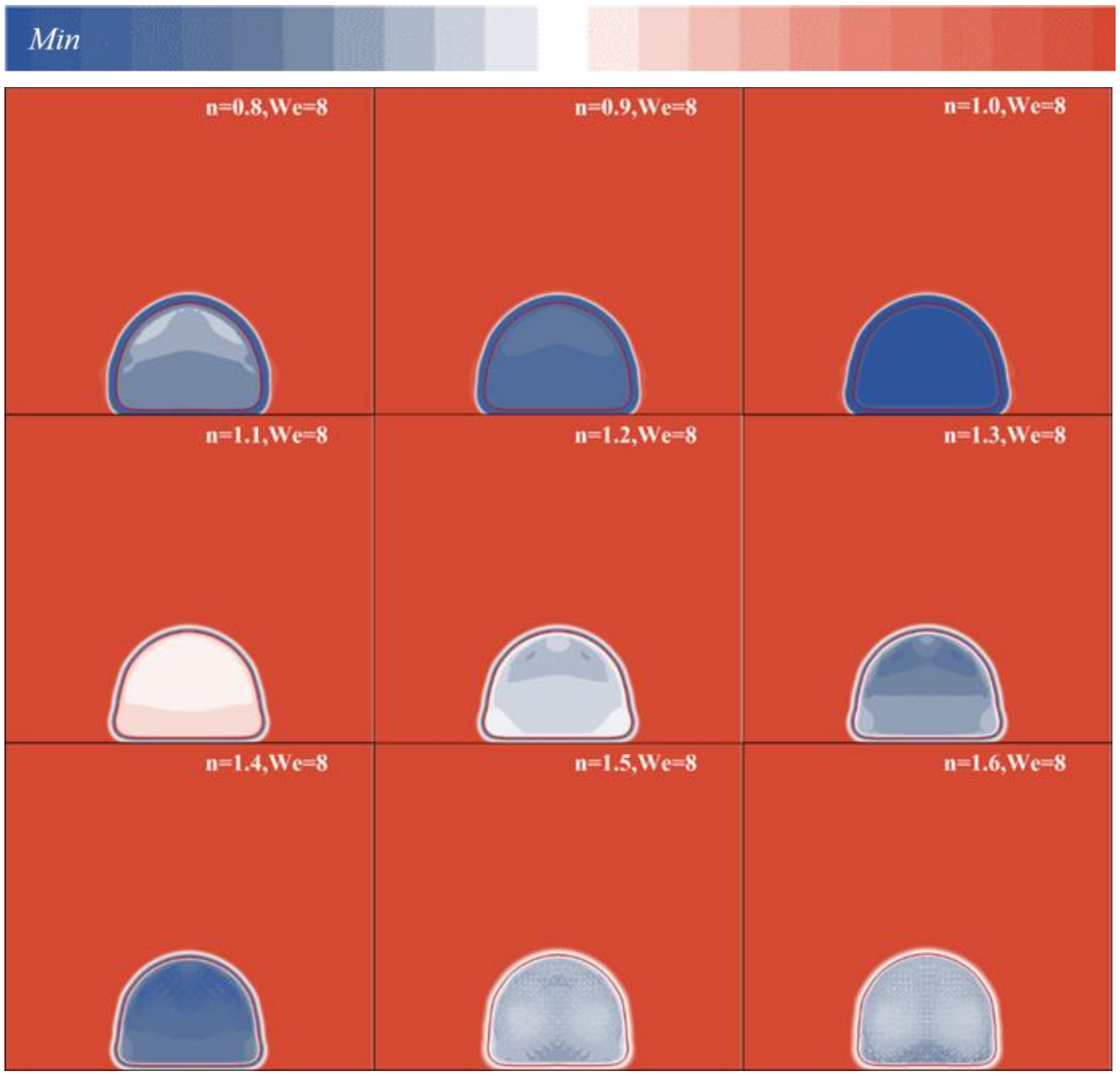

(a) $t^*=0.282$

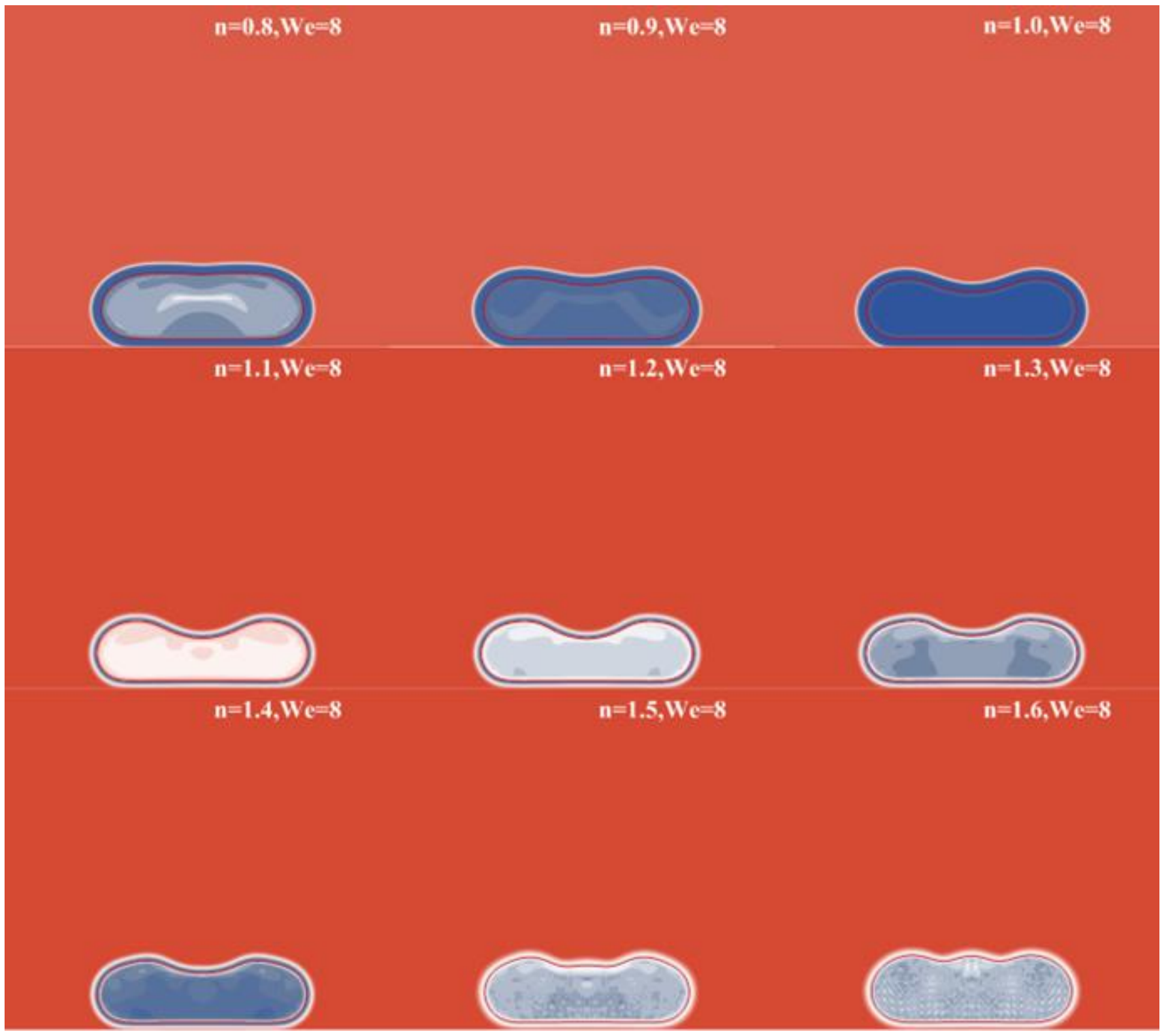

(b) $t^*=0.776$

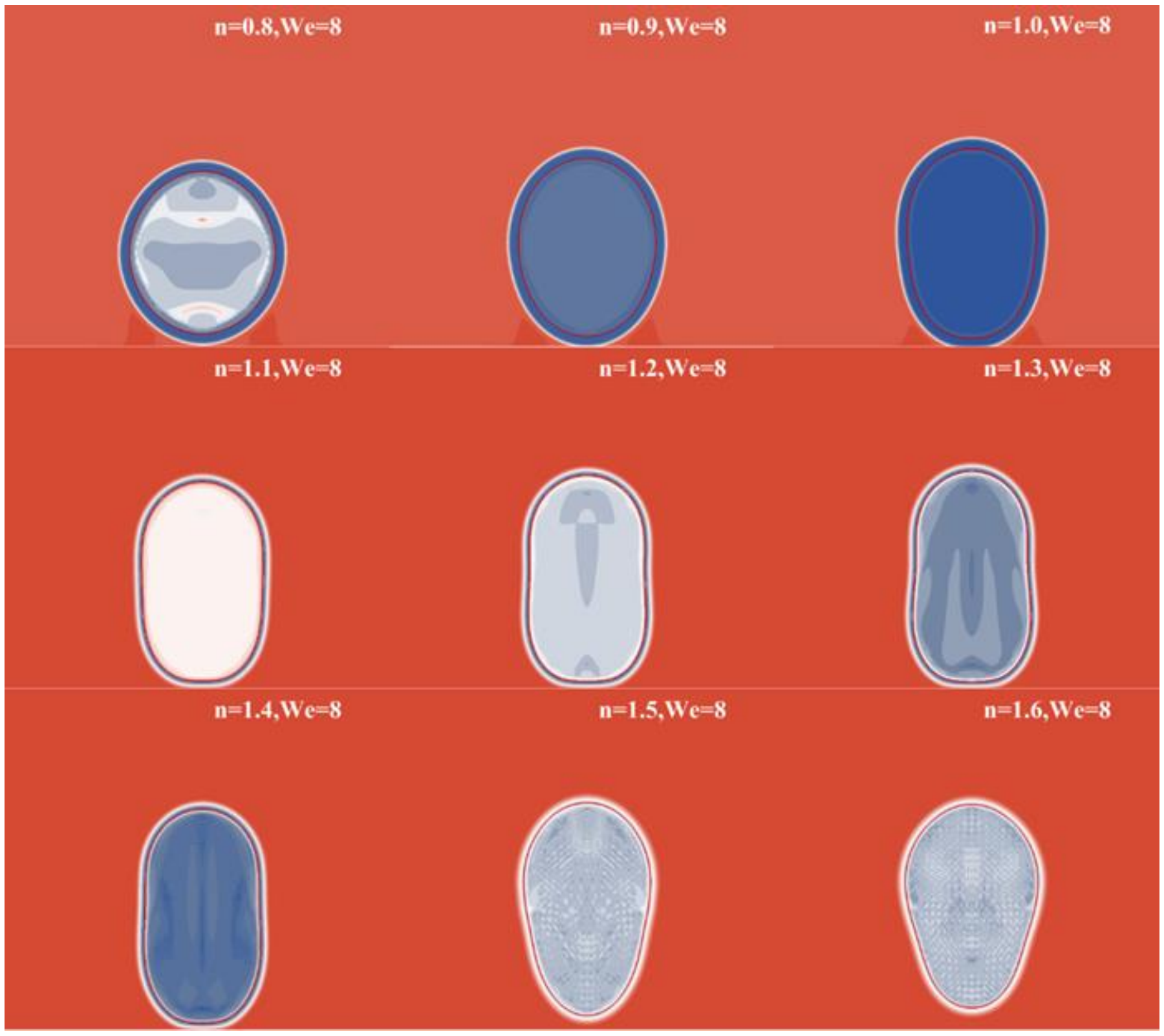

(c) $t^*=1.905$

Fig. 11. Comparison of apparent viscosity fields and morphological evolution of droplet impact for $n$ = 0.8-1.6 at $We$ = 8.

As shown in Fig. 11 (a), the droplets with different power-law indices are undergoing impact and early spreading at $t^*=0.282$. Their macroscopic cross-sectional profiles are all approximately semicircular, but clear differences have already developed in the internal apparent viscosity distributions. Higher shear rates are primarily located at the droplet bottom and in the laterally spreading region. In the portion of the droplet bottom contacting the substrate, flow stagnation produces a high shear rate, and consequently, the apparent viscosity is low for shear-thinning fluids and high for shear-thickening fluids. For shear-thickening droplets, liquid preferentially flows toward the regions of lower apparent viscosity. This causes the high-apparent-viscosity region to rapidly extend toward the three-phase contact line and form an incipient mushroom-like shape. While for shear-thinning droplets, although a low-apparent-viscosity region is present, its greater ease of internal flow reduces the local shear rate, which allows the apparent viscosity to recover and yielding an overall behavior closer to that of a Newtonian fluid. This nonuniform apparent viscosity distribution arising from local shear-rate differences is consistent with the local viscosity-focusing phenomenon reported in previous studies [30]. Huijgen *et al*. previously found that non-Newtonian droplets can have substantially different local viscosity distributions even when their mean viscosities are similar, thereby affecting post-collision morphological evolution [50]. By contrast, apparent viscosity in the case $n=1$ is independent of shear rate. Thus, the viscous effects are uniformly distributed within the Newtonian droplet, and changes in shear rate do not alter its apparent viscosity. Along with this point, similar macroscopic droplet shapes during early impact do not im0ply identical internal flow states. At this stage, the overall deformation is primarily controlled by the initial inertia, while local viscosity differences associated with $n$ have not yet become clearly visible in the external profiles. Nevertheless, these differences already affect local flow at the droplet bottom and in the spreading region and progressively lead to different central depressions and subsequent retraction morphologies.

As the droplet spreading proceeds to $t^*=0.776$, Fig. 11 (b) shows central depressions of different depths. These depressions result from the gas beneath the droplets flowing back toward the top under shear effects. The central depression weakens as $n$ deviates from 1, although the local flow mechanisms producing this outcome differ between shear-thinning and shear-thickening droplets. In shear-thinning droplets, the lower apparent viscosity in high-shear regions reduces local viscous resistance, but the high zero-shear viscosity impedes deformation. Moreover, a smaller $n$ produces a larger apparent viscosity at the same shear rate, making the droplet deformation more difficult. Thus, the depression weakens with increasing shear thinning. For shear-thickening droplets, stronger shear thickening also makes deformation more difficult, and hence the depression progressively disappears as $n$ increases. Roshchin *et al*. concluded that the nonuniform internal viscosity field of a power-law droplet substantially influences its transient deformation [51]. Along with this point, even droplets with similar external profiles may have markedly different internal apparent viscosity fields and viscous dissipation distributions, and the depth of the central depression cannot be attributed to a single uniform viscosity. After maximum spreading, the droplet rim retracts toward the center under capillary pressure. As the droplet spreading gives way to the retraction, the internal velocity and shear-rate distributions change to alter the apparent viscosity of different regions. In numerical studies of power-law droplets, Patel *et al.* reported substantial differences in energy dissipation between spreading and retraction [52]. This indicates that rheological effects behave differently at different impact stages. Therefore, the power-law index $n$ affects not only the local viscous effects during impact and spreading but also the retraction velocity and subsequent lift of the entire droplet.

During bouncing at $t^*=1.905$ shown in Fig. 11 (c), shear-thinning droplets with $n < 1.0$ have relatively rounded overall shapes and comparatively uniform mass distributions between their upper and lower portions. For $n >1.0$, however, the shear-thickening droplets elongate vertically and more liquid accumulates in the upper portion, producing a broader top and a narrower lower portion. This indicates that different regions of a power-law droplet do not retract synchronously. Furthermore, it is seen that differences in shear rate among the peripheral, lower and central regions produce corresponding differences in apparent viscosity and local viscous dissipation. These differences lead to unequal retraction velocities and degrees of deformation, ultimately yielding different departure morphologies. Additionally, as observed from the figure, the spatial distribution of apparent viscosity also influences the retraction velocity after maximum spreading, liquid convergence toward the center and upper portion, and the lift of the entire power-law droplet. This further indicates that the maximum spreading factor cannot fully capture the influence of the power-law index on droplet impact dynamics. Consequently, even droplets reaching similar maximum spreading extents under different conditions may exhibit substantial differences in internal flow, retraction morphology and near-wall state, ultimately producing different impact modes and contact times.

Overall, differences in apparent viscosity distributions from the power-law index across stages and regions affect the droplet impact, spreading, and retraction. During early impact, $n$ primarily modifies the apparent viscosity and viscous dissipation in the high-shear region at the droplet bottom, influencing near-wall radial liquid motion and the continuity of the underlying gas region. During late spreading and retraction, redistribution of the internal shear rate changes the apparent viscosity contrasts among regions. This further influences the retraction velocity, inward contraction of the near-wall liquid and disappearance of the liquid-solid connection. These processes jointly determine whether the droplet undergoes deposition after contact, contact bouncing or air-film-mediated non-contact bouncing. Even within the same bouncing mode, retraction morphology and departure from the wall can differ substantially with $n$.

## 5.3 Effect of the Weber number

Increasing the Weber number intensifies the inertial compression at the droplet bottom and radial spreading and modifies the evolution of the near-wall gas region. For example, for $n = 0.8$ discussed above, the droplet exhibits air-film-mediated non-contact bouncing at $We = 8$. While as $We$ increases to 12 or higher, the continuous gas region disappears during impact, and the behavior changes to deposition after contact. To examine the influence of the Weber number on power-law droplet impact dynamics more comprehensively, the near-wall evolution is investigated at $n = 0.8$. Fig. 12 presents the cross-sectional droplet morphologies at different times for $We=8$, 12 and 30, with particular attention to the presence and evolution of the gas layer. As can be seen in the case of $We=8$, a continuous gas gap separates the droplet from the wall throughout spreading and retraction. The droplet completes retraction and departure without direct surface contact, which corresponds to air-film-mediated non-contact bouncing. Specifically, the droplet enters the near-wall interaction stage at $t^*=0.071$, and its bottom interface deforms under the action of the confined gas. The gas gap persists throughout the subsequent spreading. After reaching maximum spreading at approximately $t^*=0.564$, the droplet experiences retractation and ultimately rebounds off the substrate. As $We$ increases to 12 and 30, it follows that the impact inertia strengthens to compress the near-wall gas layer more strongly. One can see that at $t^*=0.071$, the droplet at $We=30$ wets the wall earlier than that at $We=12$, with faster disappearance of the gas layer and earlier onset of wetting and spreading. As further illustrated in Fig. 12(a)-(f), increasing $We$ from 12 to 30 results in a larger maximum spreading extent. In contrast to the non-contact rebound observed at $We=8$, the droplets at $We=12$ and $We=30$ do not rebound and instead remain deposited on the substrate. This clearly indicates that increasing $We$ for impacting power-law droplets promotes the transition from air-film-mediated non-contact bouncing at lower $We$ to contact wetting and deposition at higher $We$.

$We = 8$

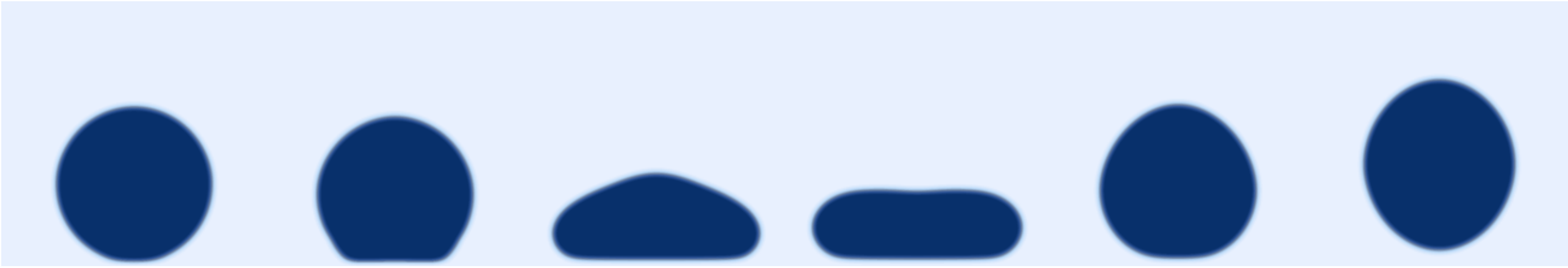

(a) $t^* = 0.071$ (b) $t^* = 0.141$ (c) $t^* = 0.564$ (d) $t^* = 0.776$ (e) $t^* = 1.623$ (f) $t^* = 1.905$

$We = 12$

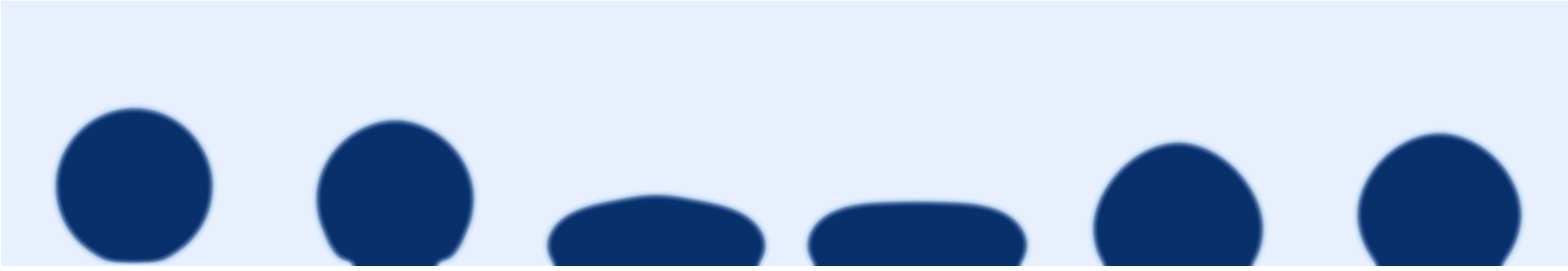

(a) $t^* = 0.071$ (b) $t^* = 0.141$ (c) $t^* = 0.564$ (d) $t^* = 0.776$ (e) $t^* = 1.623$ (f) $t^* = 7.055$

$We = 30$

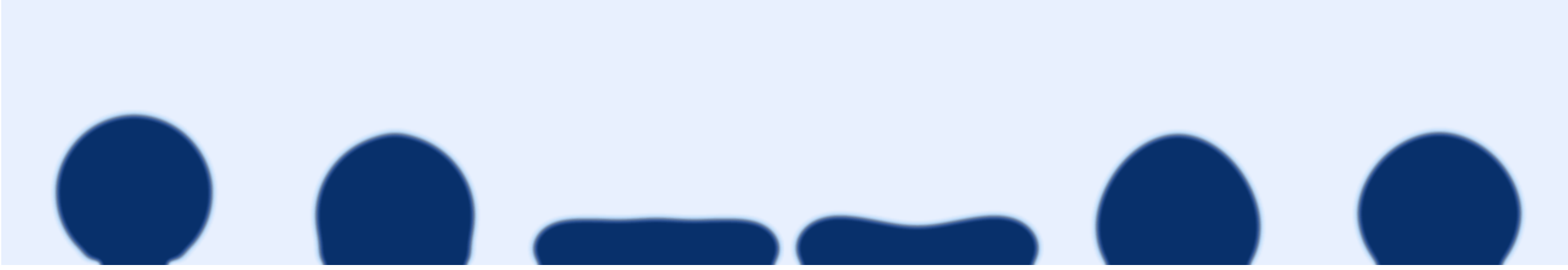

(a) $t^* = 0.071$ (b) $t^* = 0.141$ (c) $t^* = 0.564$ (d) $t^* = 0.776$ (e) $t^* = 1.623$ (f) $t^* = 7.055$

Fig. 12. Morphological evolution of droplet impact at $We$ = 8, 12 and 30 for fixed $n$ = 0.8.

The temporal evolution of spreading factor $\beta$ under different Weber numbers is illustrated in Fig. 12. As can be seen, the maximum spreading diameter increases monotonically with $We$, which confirms the promotion of stronger impact inertia on the radial spreading against capillary resistance. Nevertheless, the spreading time for the power-law droplet does not exhibit a similar monotonic dependence on the Weber number. These results indicate that the enhancement of the maximum spreading extent with increasing Weber number is not necessarily accompanied by a longer spreading duration. Following maximum spreading, the spreading factor $\beta$ begins to decrease, but its rate of decrease and subsequent evolution differ markedly for the three Weber numbers. The spreading factor $\beta$ for $We = 8$ exhibits the fastest overall decline and eventually reaches zero at approximately $t^* = 1.90$, which indicates a complete detachment of the droplet from the substrate. In contrast, the spreading factors for $We = 12$ and 30 decrease at progressively lower rates and gradually level off at approximately 0.67 and 0.59, respectively, indicating that the droplets remain in contact with the substrate within the time interval. It is also worth noting that despite attaining a larger maximum spreading factor, the droplet at $We = 30$ exhibits a faster overall decline in the spreading factor than that at $We = 12$. These results indicate that a larger maximum spreading for power-law droplets extent does not necessarily lead to a larger residual spreading extent. The retraction dynamics also depend on the residual internal motion, local rheological responses and viscous dissipation. Consequently, for power-law fluid droplets, the effect of Weber number may modify the spatial distributions of shear rate and apparent viscosity even at a fixed power-law index, thereby influencing both the spreading and retraction dynamics.

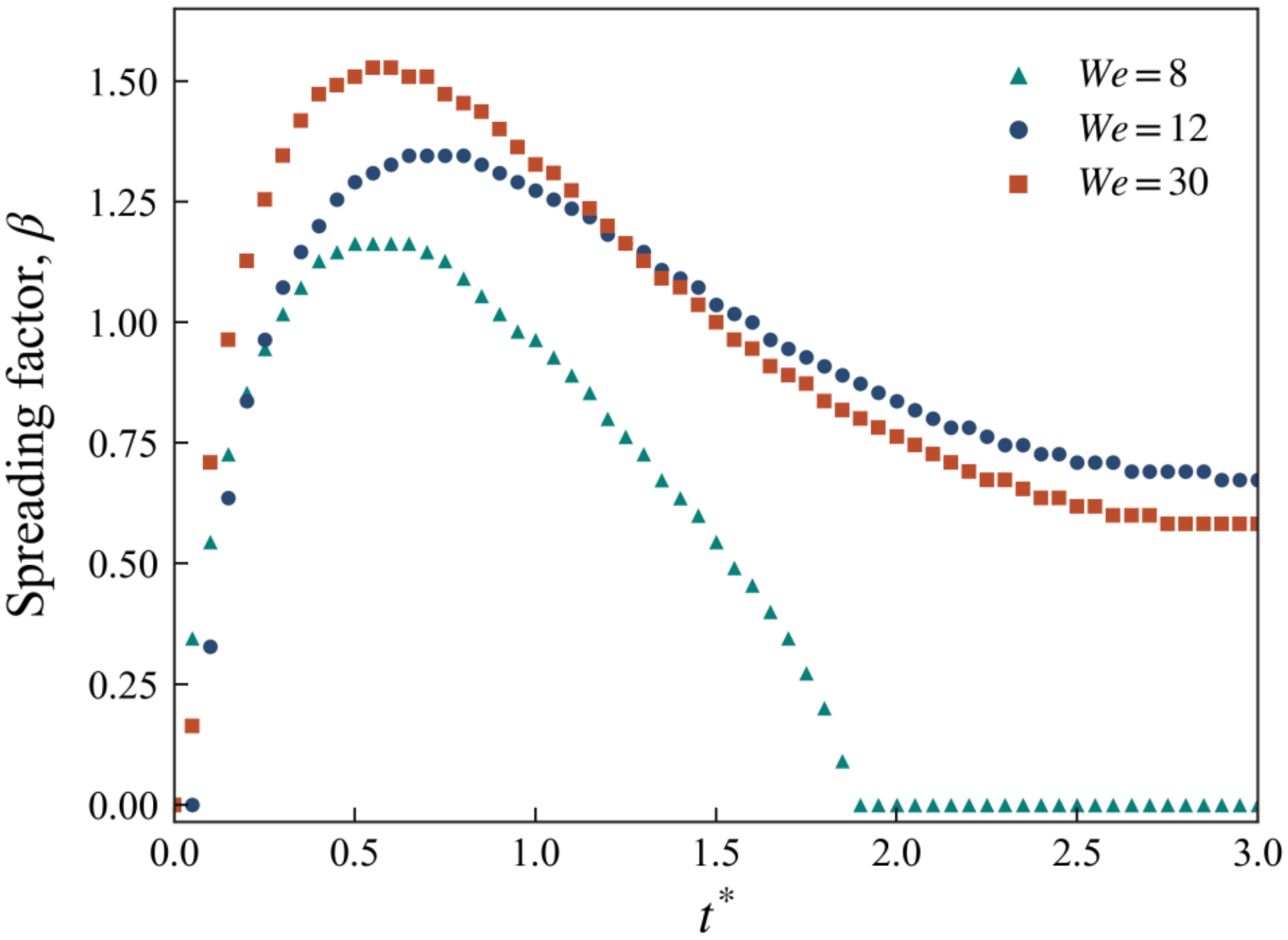

Fig. 13. Time evolution of the spreading factor for the droplet with $n = 0.8$ at different $We = 8$, 12 and 30.

To analyze the rupture of the continuous near-wall gas film at higher $We$, the pressure distributions during impact and wetting are examined in Fig. 14 for $n = 0.8$ and $We = 30$. At $t^* = 0.017$ shown in Fig. 14 (a), the inertial compression produces a high-pressure region in the lower-middle portion of the impacting droplet. As the droplet bottom approaches the surface, the intervening gas is rapidly compressed to form a pronounced local high-pressure region beneath the droplet. As shown in Fig. 14 (b), the pressure is high near the center of the droplet bottom and decreases upward. The localized high pressure drives the confined gas radially outward along the droplet bottom, while the liquid film extends downward and radially outward. This phenomenon is consistent with previous studies on Newtonian droplet impact that the compressed gas exerts an opposing pressure on the droplet bottom, and thus delays the direct liquid-solid contact [53]. The radial drainage of confined near-wall gases competes with the continued approach of the droplet, while the air cushioning can delay the direct contact with solid surface [48]. As the droplet continues to approach the wall under the influence of inertia [Fig. 14 (a)–(c)], the underlying gas region progressively contracts, and the near-wall gas film becomes increasingly thin. This indicates that the stability of the continuous gas film depends on the competition between the droplet approach and the radial drainage of the confined gas. As illustrated by the enlarged lattice view in Fig. 15, the compression of confined gases generates a high-pressure region in the gap, which cushions the droplet bottom and helps to maintain the gas separation. However, when the droplet approaches the solid surface too rapidly, the confined gas is squeezed radially out ward at a high velocity, leading to rapid thinning of the intervening gas film. Subsequently, as shown in Fig. 14(c), the continuous gas film ruptures locally in its central region, which leads to the formation of a liquid-solid connection and the onset of wetting. It would be noted that a similar wetting phenomenon induced by this central-dimple instability of the air film has been reported by Zhang [54]. As the droplet continues spreading laterally [Fig. 14 (d)-(e)], the wetted region expands radially outward, and the droplet transitions from gas separation to wetting and spreading.

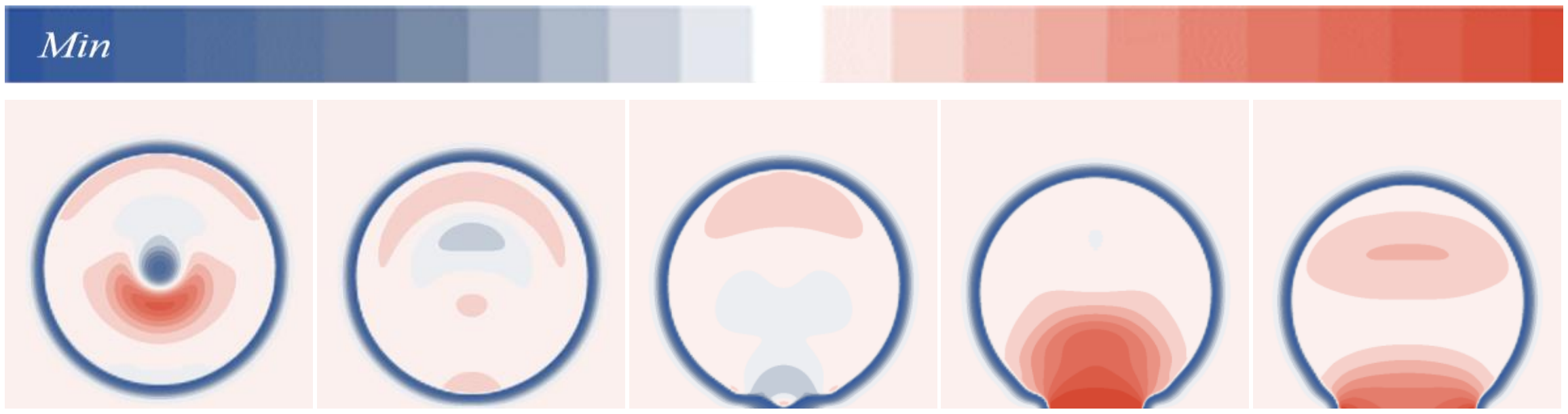

(a) $t^*=0.017$  (b) $t^*=0.035$  (c) $t^*=0.053$  (d) $t^*=0.071$  (e) $t^*=0.088$

Fig. 14. Pressure distributions during droplet wetting on the substrate for $n=0.8$ and $We=30$.

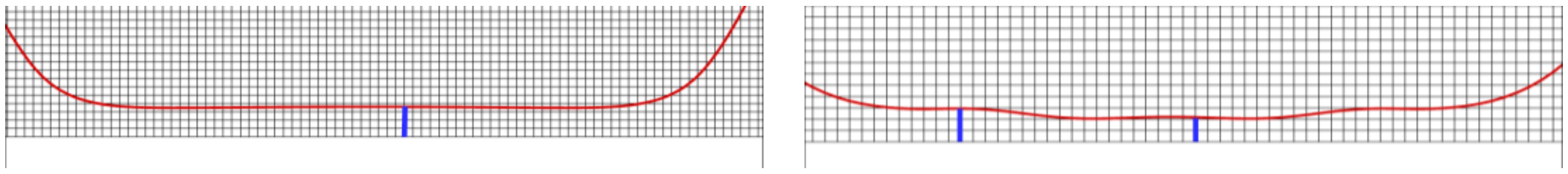

With the gas layer present  Before the gas disappears in a wetting case

Fig. 15. Schematic of the distance between the droplet bottom and the substrate.

The above analysis shows that persistence of the gas layer beneath the droplet is governed by the competition among inertia-driven gap compression, radial drainage of the confined gas and cushioning by gas pressure. At lower $We$, the pressure generated in the confined gas slows the continued approach of the droplet bottom, and the gas gap to persists into retraction. While at higher $We$, stronger impact inertia compresses the gas gap more rapidly. When the air film is compressed to very small scales, rarefied-gas effects modify the pressure and promote the final collapse [55]. Once such collapse establishes a liquid-solid connection, the energy required for the liquid to leave the wall increases substantially. This explains why a droplet can remain attached without bouncing even as $We$ increases, which is shown in the comparison between $We=8$ and $We=30$ in Fig. 12. Therefore, increasing $We$ changes not only the extent of spreading but also the ability to maintain a continuous near-wall gas region. The two combined effects may affect retraction and departure morphology after maximum spreading. Note that the mode transition is also influenced by the power-law index $n$. As illustrated by the results of $We=12$ in Fig. 12, despite sharing the same gas-cushion rupture mechanism, droplets with $n=0.8$ and $n=1.0$ exhibit Mode I and Mode III, respectively. In this regard, the influence of $We$ on the impact outcome of a power-law droplet cannot be reduced to simply enhancing or suppressing bouncing. Increasing $We$ can change the near-wall gas state, but after a liquid-solid connection forms, the final outcome also depends on rheology and viscous resistance during droplet retraction.

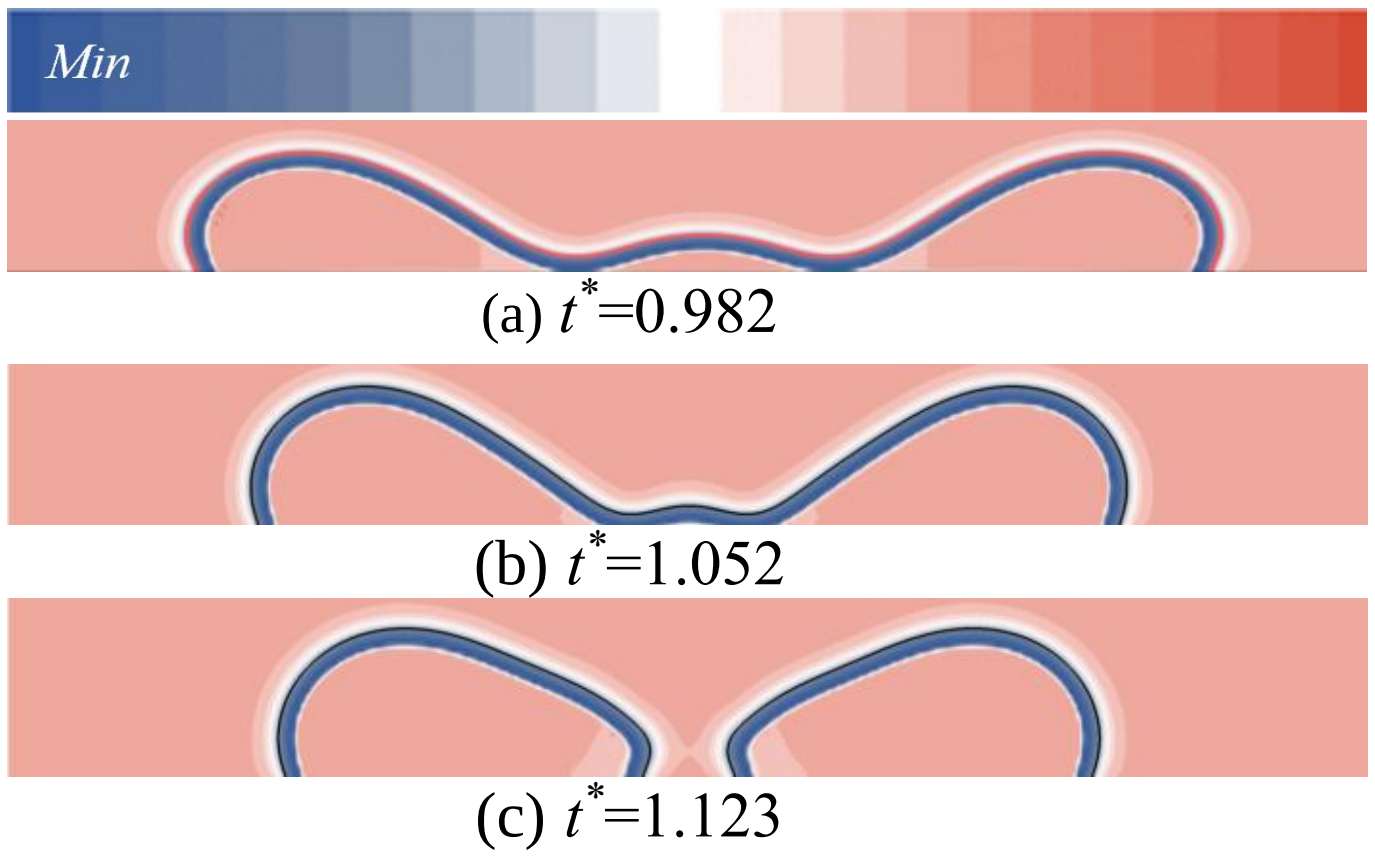

Fig. 16. Pressure distributions during droplet splitting for $n=1.2$ and $We=60$.

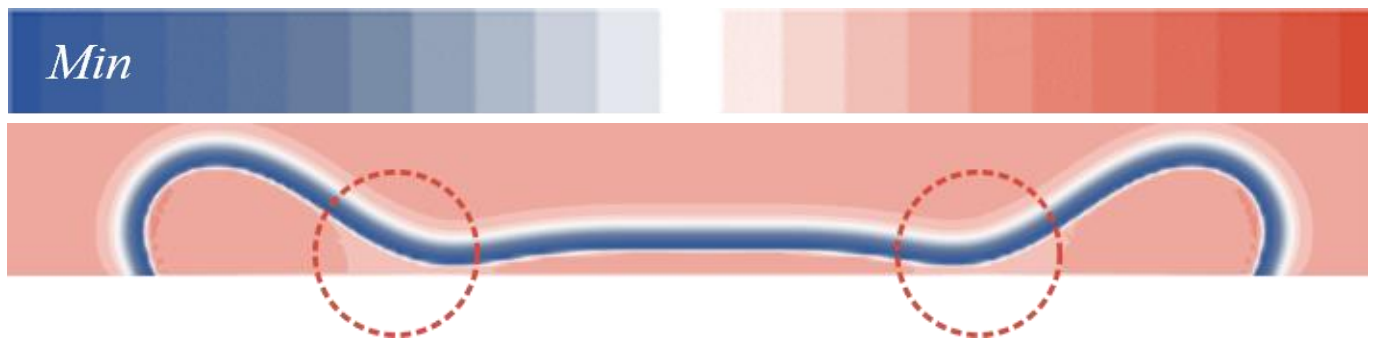

Fig. 17. Pressure distributions of the droplet at $t^*=0.772$ for $n=1.2$ and $We=60$. The red dashed lines mark the regions with greater negative pressure.

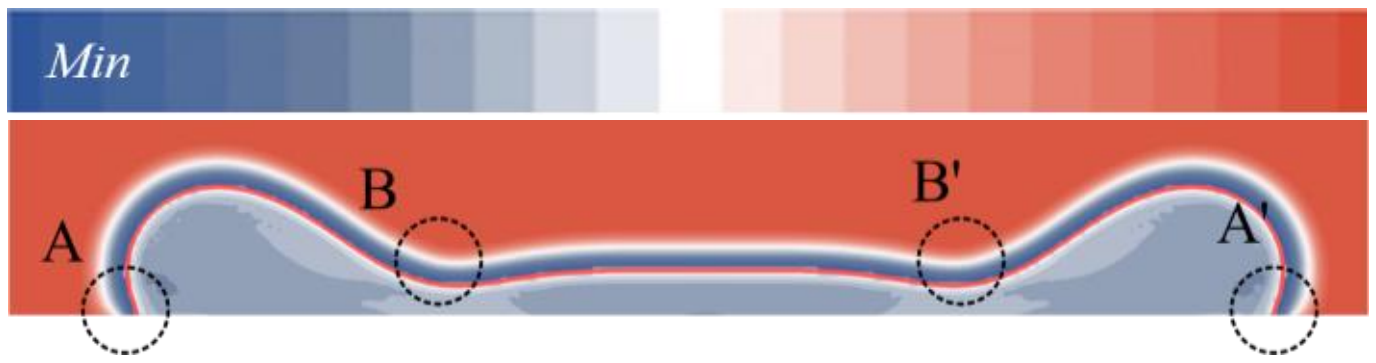

Fig. 18. Apparent viscosity distribution of droplet at $t^*=0.772$ for $n=1.2$ and $We=60$. BB′ represents the thinning inner annular region of the droplet, while AA′ represents the outer rim region spreading outward.

As the impact Weber number increases further, the maximum spreading extent increases markedly. The simulations show that when the central liquid film becomes sufficiently thin during spreading, the droplet center may rupture under certain conditions to form a hollow liquid ring, while slender liquid columns and satellite droplets may even appear during retraction. Fig. 16 presents the cross-sectional pressure distributions during droplet spreading and splitting at $n=1.2$ and $We=60$. As clearly shown in Fig. 16 (a)-(c), the central liquid film gradually becomes thinner and eventually ruptures to form a hollow liquid ring. Based on three-dimensional phase-field simulations, Wu *et al.* [56] previously pointed out that the evolution of annular liquid structures is jointly influenced by surface energy, kinetic energy, and viscous dissipation. To investigate the underlying mechanism of this phenomenon, Fig. 17 presents the pressure distribution of the droplet at $t^*=0.772$. During early retraction, the droplet exhibits a thin center and a thick outer rim. At this stage, the central liquid film has a relatively small curvature and thus a large radius of curvature, resulting in a very small Laplace pressure difference predicted by $\Delta p = 2\sigma / R$. As a result, the pressures on both sides of this interface are nearly equal and provide little driving force for the liquid motion. Thus, the liquid flow is primarily driven by the high-pressure region at the outer rim. Further as shown in Fig. 18, due to the high-pressure region at the outer rim near AA′, the outer rim continues to spread outward, while the annular region at BB′ continuously extends inward and downward toward the substrate, resulting in a relatively high apparent viscosity. This ultimately produces a morphology with a slightly thicker center, the thinnest surrounding annular region and the thickest outer rim. According to the Young-Laplace equation, a more strongly curved interface produces a larger pressure difference across the interface. Thus, at the same external gas pressure, an interface with a smaller radius of curvature therefore has a higher internal pressure. Accordingly, the pressure in the central region of the droplet increases, as shown in Fig. 16 (a). Two high-pressure regions are thus formed at the droplet center and the outer rim, separated by an annular low-pressure region located near BB′ shown in Fig. 18. The central liquid accelerates through the narrow passage at BB′ and rapidly flows toward this lower-pressure region, and eventually a new free surface forms under the action of surface tension, resulting in the formation of a liquid ring.

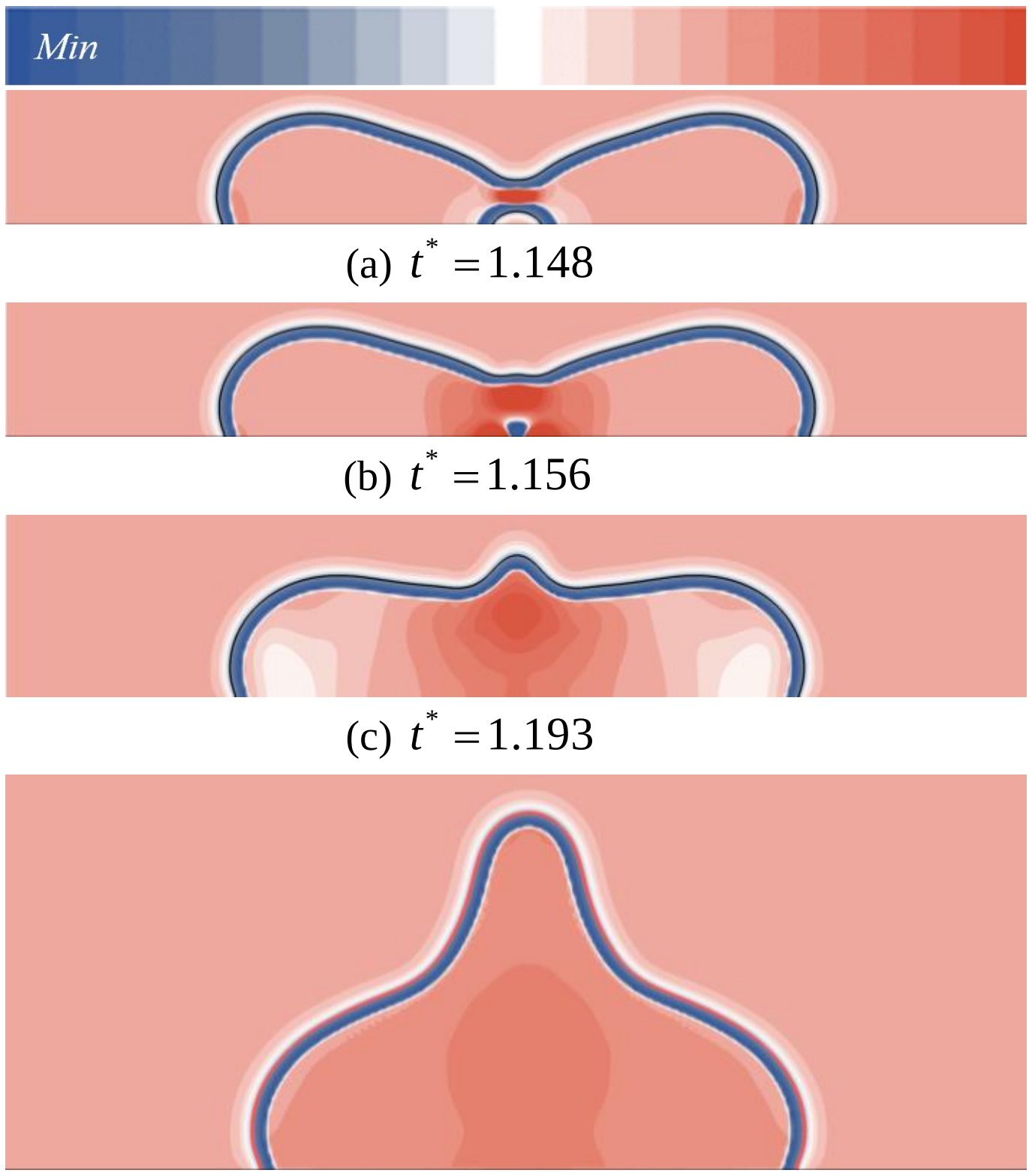

(a) $t^* = 1.148$

(b) $t^* = 1.156$

(c) $t^* = 1.193$

(d) $t^* = 1.333$

Fig. 19. Pressure distributions during coalescence of the split droplet for $n$=1.2 and $We$=60.

After the liquid ring forms, the high-pressure region at the outer rim drives the liquid toward the center again and can even cause coalescence, as shown in Fig. 19. During this process, a small gas cavity forms at the center of the droplet bottom [Fig. 19 (a) and (b)]. When the inward liquid retraction closes the cavity bottom, the compression waves generated by the abrupt pressure rise propagate upward and deform the droplet top [57] and induce a tendency toward jetting [Fig. 19 (c)]. Following the coalescence, the high pressure at the droplet center rapidly propagates outward to force the entire droplet, including its top region, into a garlic-bulb-like shape [Fig. 19 (d)]. This upward pressure subsequently drives the droplet to bounce.

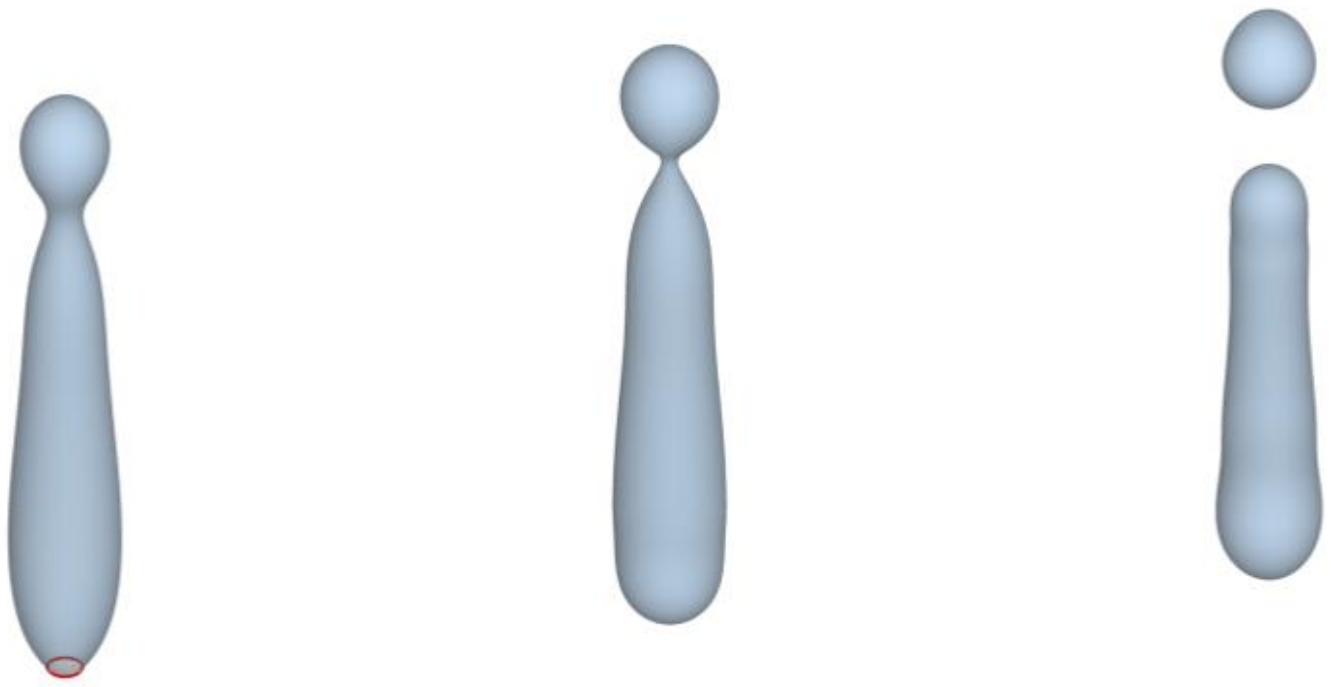

(a) $t^* = 2.526$ (b) $t^* = 2.806$ (c) $t^* = 3.017$

Fig. 20. Time sequence of density-field morphologies during droplet breakup into satellite droplets for $n=1.2$ and $We=100$.

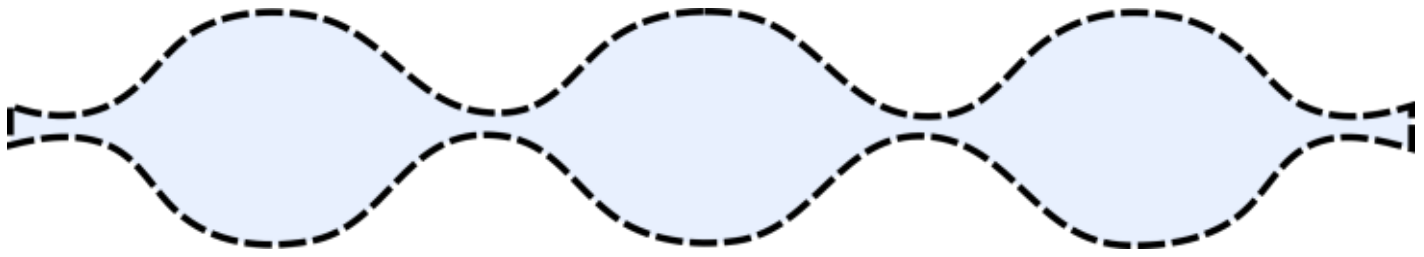

Fig. 21. Schematic of the shape associated with the Plateau-Rayleigh instability.

Fig. 20 illustrates a typical process in which a droplet splits into two satellite droplets under a higher $We=100$. The two mechanisms described above may coexist or occur independently. As can be seen, shear thickening favors the formation of elongated droplets and gas cavities at $We=100$. Liquid retracting toward the center after splitting and coalescence locally forms a slender liquid column or liquid bridge. The breakup from the liquid column is observed after $t^*=2.526$, and the upper liquid escapes the constraint of the lower column to form a satellite droplet. The complex morphological evolution at high $We$ here is consistent with those of Asai *et al.* [58], who experimentally observed cavity-collapse-induced jetting and secondary droplet formation through liquid-column breakup in droplet impacts. For the satellite droplet formation under the considered conditions, it may arise from two different mechanisms, i.e., singular jetting or Rayleigh-Plateau-type capillary instability. The singular jetting results from the focusing of compression waves generated at the instant when the bottom of a gas cavity trapped during retraction closes. Thus, a gas cavity must exist beforehand while its presence does not necessarily trigger a singular jet. In addition, the breakup can also occur without a gas cavity forming during droplet retraction. When a droplet bounces in an elongated shape [59], it can be idealized as a liquid column with several regions of curvature imbalance, which resembles the bowling-pin shape as shown in Fig. 21. If the column length exceeds approximately 22/7 times its diameter, the shape is in unstable equilibrium. According to the Plateau-Rayleigh instability, any small disturbance is then amplified, causing surface tension to split the droplet into satellite droplets [57]. This behavior occurs only once $We$ becomes sufficiently large.

The above results indicate that Weber number modifies impact dynamics of power-law droplets at two levels. At low and moderate $We$, stronger impact inertia primarily changes the continuity of the near-wall gas region. This further induces the transitions among air-film-mediated non-contact bouncing, contact bouncing and deposition after contact. At higher $We$, the lateral spreading is markedly enhanced, and after maximum spreading, the droplet progressively develops a thin center and thick peripheral region, followed by complex structures such as hollow liquid rings, slender liquid columns and satellite droplets during retraction. Meanwhile, the power-law index continuously influences the droplet spreading and retraction by modifying the apparent viscosity and local viscous effects in high-shear regions. Consequently, both the transition ranges between impact modes and the subsequent morphologies at high $We$ vary substantially with $n$.

## 5.4. Phase diagram of impact modes

The influence of the power-law index and Weber number on droplet impact dynamics are analyzed above. It has been revealed that $n$ modifies the local apparent viscosity and its spatial distribution, while $We$ controls the inertial compression at the droplet bottom and the intensity of radial spreading. The two characteristic parameters combinedly affect the continuity of the near-wall gas region and the whether a liquid-solid connection, once formed, disappears during retraction. To summarize such coupled effects, the simulation results over $n=0.4\sim1.6$ and $We=8\sim150$ are compiled into an $n$-$We$ phase diagram for the impact patterns of power-law droplets. Fig. 4 presents the impact mode at each parameter point and delineates the boundaries between modes. As $n$ varies, three different transition paths can be observed over a range of Weber numbers. For $We=8$ shown in Fig. 22, the droplet changes from Mode I (deposition after contact) to Mode II (air-film-mediated non-contact bouncing) within $n \in (0.7, 0.8)$. While for $We=12$, increasing $n$ produces the sequence Mode I (deposition after contact), Mode III (contact bouncing), and Mode II (air-film-mediated non-contact bouncing). Specially, the transition from the adhesion to contact bouncing at $We$=12 occurs within $n \in (0.8, 0.9)$, while that from contact bouncing to air-film-mediated non-contact bouncing occurs within $n \in (1.0, 1.1)$. When $We \geq 30$, only the transition from Mode I to Mode III is observed within $n \in (0.8, 0.9)$. On the other hand, the influence of $We$ on impact patterns exhibits a pronounced dependence on fluid rheology. For power-law droplets with $n \leq 0.7$, no mode transition is observed over the investigated $We$ range, and all cases exhibit Mode I. At $n$=0.8, the droplet changes from Mode II to Mode I within $We \in (8, 12)$, and for $n$=0.9 and 1.0, the transition from Mode II to Mode III also occurs within $We \in (8, 12)$, while for $n \geq 1.1$, this transition shifts to the region within $We \in (12, 30)$. This suggests that increasing $We$ does not simply enhance or reduce the droplet's ability to bounce, and it modifies the ability to maintain gas separation beneath the droplet. Once a liquid-solid connection forms, the final outcome, deposition after contact or contact bouncing, also depends on subsequent retraction.

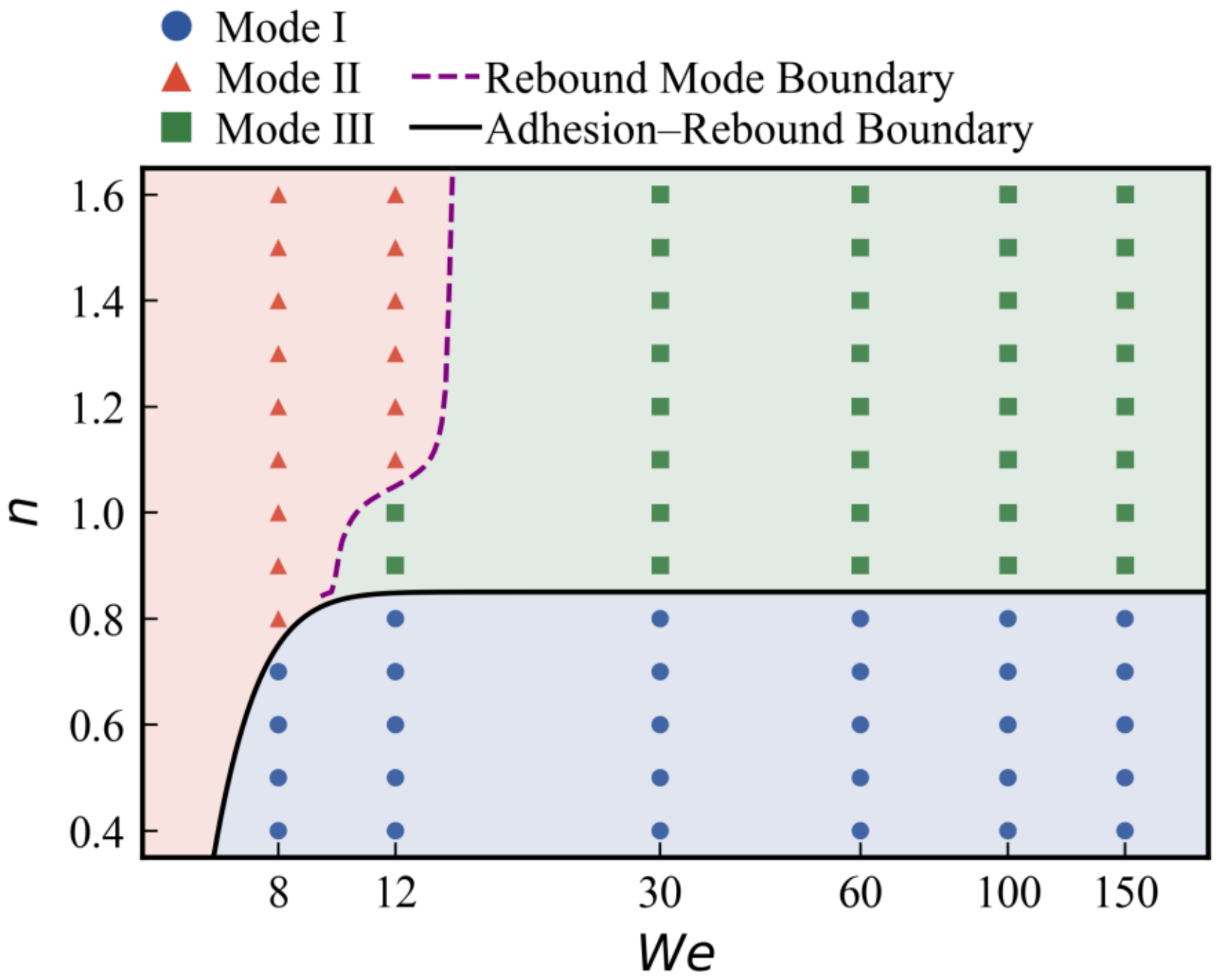

Fig. 22. Phase diagram of impact mode distribution for power-law droplets in the $n$-$We$ parameter space.

The mode boundaries depicted in Fig. 22 can be distinguished through two characteristic dynamical processes. The first is whether the near-wall gas separation persists, which distinguishes the air-film-mediated non-contact bouncing from deposition after contact (adhesion). The second is whether an established liquid-solid connection disappears during retraction, which further distinguishes contact bouncing from deposition after contact. To predict these transition ranges and determine the critical Weber numbers at different power-law indices, the boundaries in the phase diagram are fitted numerically. For the boundary separating the deposition after contact (Mode I) from bouncing (Mode II and Mode III), it is expressed as

$$n = a_1 \times \left(1 - \exp(-b_1 \times (We - c_1))\right) + d_1 \tag{24}$$

where the fitted parameters are $a_1 = 0.078210$, $b_1 = 1$, $c_1 = 8.249115$ and $d_1 = 0.772151$. Then, the critical Weber number $We_{cr1}$ for a given power-law index $n$ is obtained and written as

$$We_{cr1}(n) = 8.249115 - \ln\left[1 - \frac{n - 0.772152}{0.078210}\right] \tag{25}$$

Similarly, within the bouncing region, the boundary between cases with a gas cushion (Mode II) and those without a gas cushion (Mode III) is fitted using a tangent function

$$n = a_2 \times \tan\left(b_2 \times (We - 12)\right) + y_0 \tag{26}$$

where the fitted parameters are $a_2 = 0.04$, $b_2 = 0.5959$, and $y_0 = 1.05$. This equation gives the critical Weber number $We_{cr2}$ as

$$We_{cr2}(n) = 12 + \frac{1}{0.595918} \arctan\left(\frac{n - 1.05}{0.04}\right), \qquad We \in (9.37, 14.63) \tag{27}$$

An initial examination of the mode boundaries indicates that shear thickening ($n > 1$) favors persistence of the gas cushion, extending Mode II to higher $We$. This is consistent with the larger $We_{cr2}$ predicted by the arctan function when $n > 1.05$. To evaluate the predictive performance of the above two boundary correlations, the corresponding critical Weber numbers are calculated for different $n$ using the equations and compared with the simulated outcomes, as shown in Table 3. For the $n$-$We$ parameter points listed in the table, the modes predicted by these correlations agree with the numerical results.

Table 3. Validation of the fitted formulae for predicting droplet impact modes.

| Case（$We$, $n$） | Predicted mode | Simulated mode |
| --- | --- | --- |
| (5, 0.62) | Mode II | Mode II |
| (5, 0.73) | Mode II | Mode II |
| (9, 0.45) | Mode I | Mode I |
| (9, 0.5) | Mode I | Mode I |
| (9, 0.62) | Mode I | Mode I |
| (9, 0.73) | Mode I | Mode I |
| (10, 1.08) | Mode II | Mode II |
| (12, 1.57) | Mode II | Mode II |
| (13, 3.24) | Mode II | Mode II |
| (15, 1.08) | Mode III | Mode III |
| (16,1.57) | Mode III | Mode III |
| (18, 3.24) | Mode III | Mode III |
| (180, 0.73) | Mode I | Mode I |
| (180, 0.90) | Mode III | Mode III |

## 5.5. Contact time and maximum spreading factor

The maximum spreading factor ($\beta_{max}$) and contact time ($t_c$) characterize the spatial and temporal scales of droplet impact, respectively. As noted in Deng *et al.* [60], $\beta_{max}$ quantifies the maximum lateral deformation during inertial spreading, while $t_c$ measures the time from impact to detachment, including both spreading and retraction. Thus, the two characteristic quantities are examined below, together with the near-wall density field, to analyze the dynamical differences between impact modes. It should be noted that for the cases in Mode I, the droplet ends in deposition after contact and does not leave the wall within the observation period. Therefore, no finite contact time is assigned to these cases, and they are excluded from the contact-time comparisons with bouncing cases.

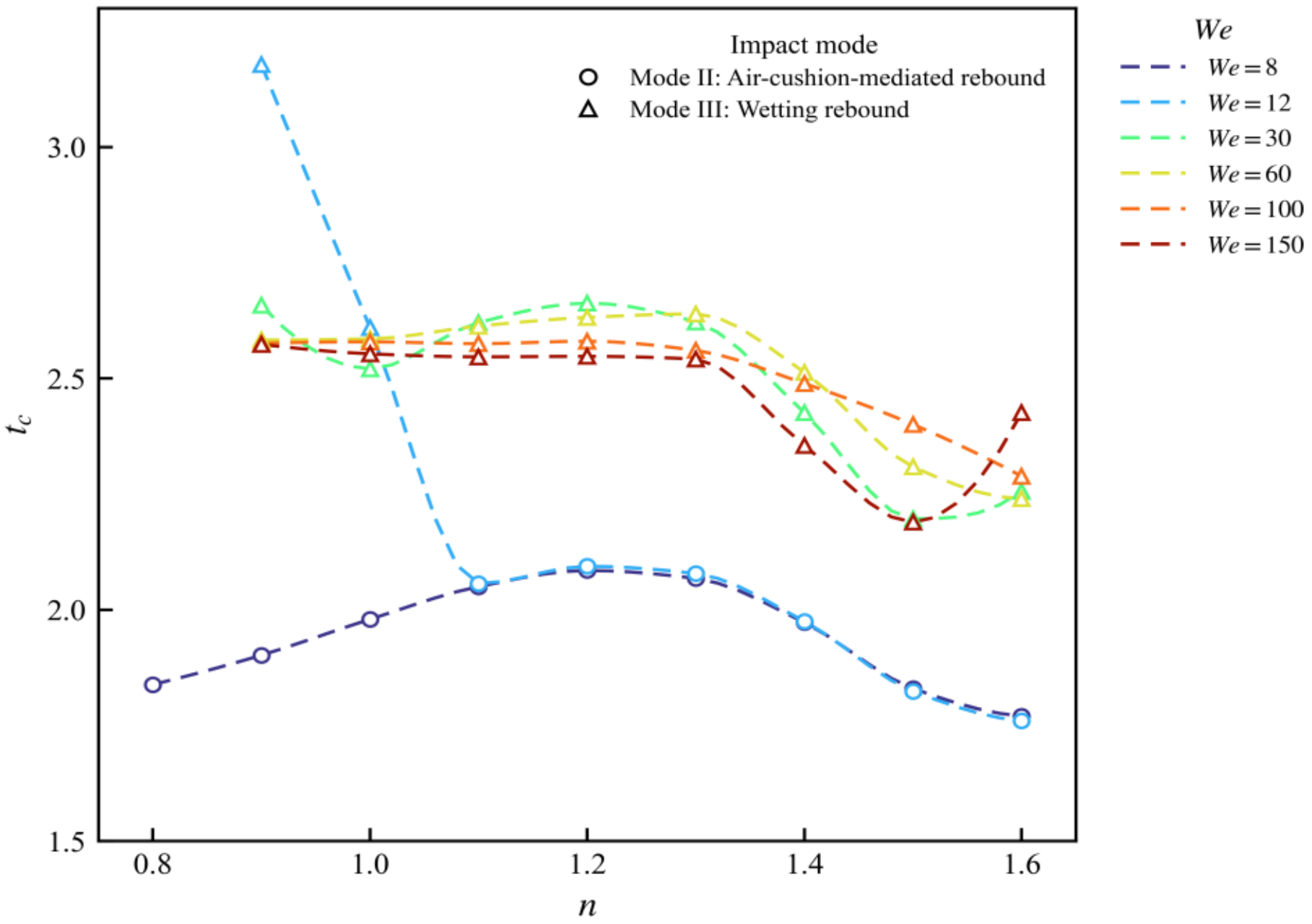

Fig. 23. Variation of the contact time $t_c$ with the power-law index $n$ at different Weber numbers.

Fig. 23 plots the contact times for Mode II and Mode III under different power-law indices and Weber numbers. As clearly shown in Fig. 23, two bouncing modes occupy separated contact-time ranges, namely, 1.760-2.094 for air-film-mediated non-contact bouncing and 2.189-3.179 for contact bouncing, with no overlap. In the overall distribution, the numbers of contact-time data points differ between the two bouncing modes. The air-film-mediated non-contact bouncing generally has shorter contact times, whereas the contact bouncing has longer contact times. For Mode II, the contact time $t_c$ is relatively insensitive to the changes in $n$ and $We$. For example, $t_c$ ranges from 1.770 to 2.085 when $We=8$ and $n=0.8\sim1.6$, while ranges from 1.760 to 2.094 when $We=12$ and $n=1.1\sim1.6$. Although droplets with different $n$ exhibit different apparent viscosity distributions and departure morphologies during retraction, their contact times remain within a similar overall range. In classical studies of bouncing droplets, it have shown that under non-wetting conditions without significant contact-line pinning, the contact time is primarily governed by the inertial-capillary timescale over a broad range of Weber numbers and is relatively insensitive to the impact velocity [61]. Consistent with this behavior, the contact times for Mode II (air-film-mediated non-contact bouncing), as seen from Fig. 23 are likewise concentrated within a narrow range. The contact time fluctuates irregularly with the power-law index, and such fluctuations are amplified by the coupling effect of $n$ and $We$ due to the dynamical evolution of apparent viscosity. From a mode-based perspective, when gas separation between the droplet and solid surface persists throughout the process, the droplet mainly undergoes inertial spreading, capillary retraction and whole-droplet lift, with relatively small variations in the time from impact to departure. For contact bouncing (Mode III), it generally has longer contact times. As shown in Fig. 20, most $t_c$ values of Mode III at $We \geq 30$ lie between 2.2 and 2.7, which are greater than those of Mode II at $We<12$. Additionally, both $n=0.9$ and $n=1.0$ at $We=12$ exhibit contact bouncing near mode-transition boundaries (see Fig. 22), with contact times of 3.179 and 2.610, respectively. Such long contact time may be associated with the delayed retraction and final detachment in the critical boundary region. This indicates that the contact-time variations are more pronounced near these boundaries. Increasing $n$ to 1.1 induces the air-film-mediated non-contact bouncing and reduces the contact time to 2.057. Similarly, at $n=1.1$, increasing $We$ from 12 to 30 changes the mode from the air-film-mediated non-contact bouncing to the contact bouncing and increases the contact time from 2.057 to 2.621. In this regard, transitions between bouncing modes are accompanied by marked changes in contact time. Upon introducing wetting effects, the interval from impact to final departure is generally increased because detaching from the substrate requires a greater expenditure after the droplet has wetted it.

The above variation of $t_c$ with $n$ and $We$ indicates that the abrupt changes in contact time correspond to changes in the near-wall contact state and bouncing process. During the air-film-mediated non-contact bouncing, the continuous low-density gas region between the droplet bottom and solid surface persists until departure. After the maximum spreading, the droplet does not need to undergo retraction of a wetted region; instead, it completes bouncing through the overall shape recovery and elevation of its center of mass. In contrast, the contact bouncing follows a different evolution. Once the continuous gas separation disappears during impact, the droplet wets the solid surface and forms a liquid-solid connection. Relative to the air-film-mediated non-contact bouncing, the contact bouncing additionally requires the contraction of the wetted region and disappearance of the liquid-solid connection. These processes involve greater energy dissipation and thus a longer overall retraction time, which results in the larger contact times shown in the figure. Overall, different near-wall states lead to different retraction and departure processes and, consequently, different contact times.

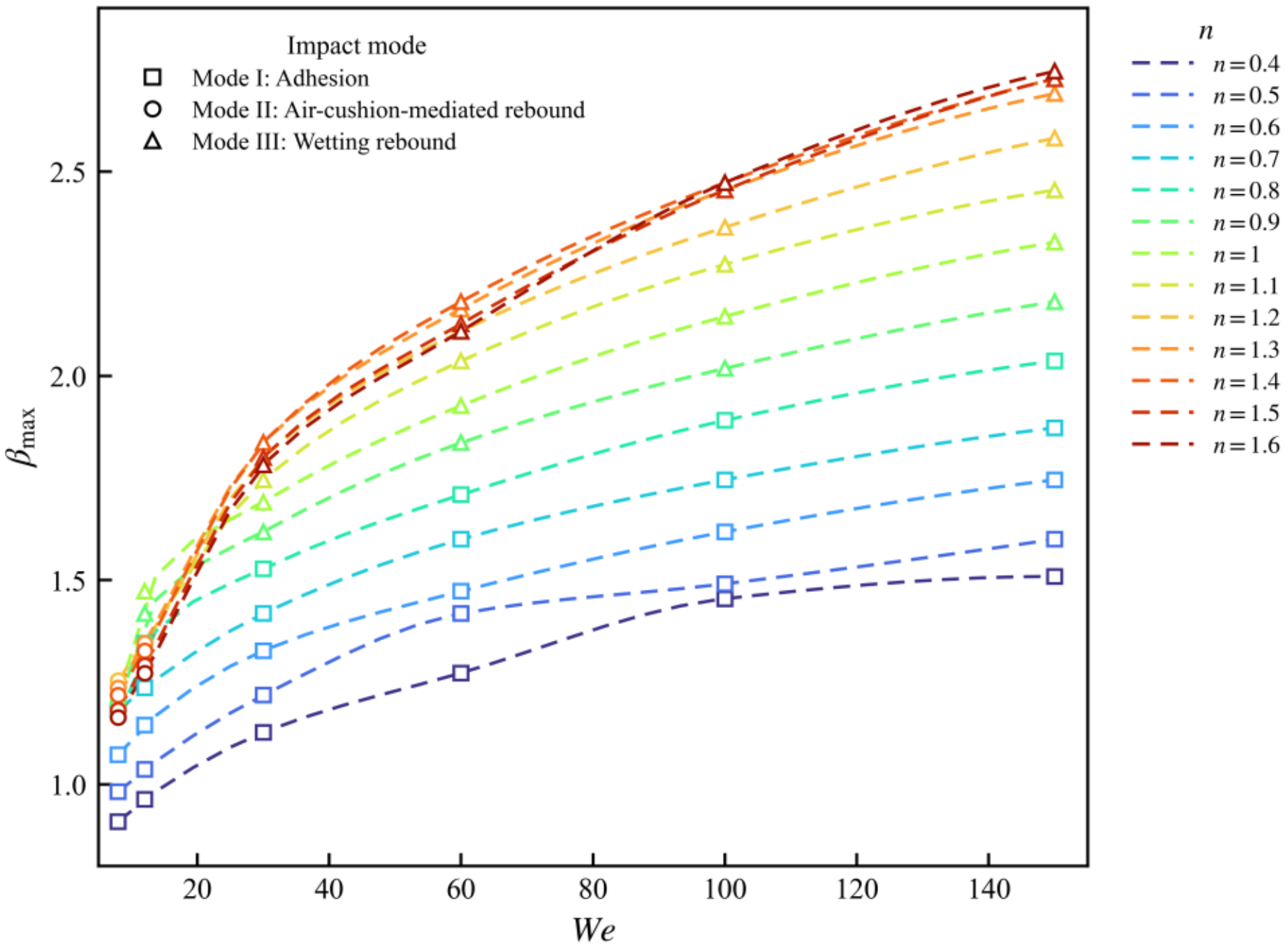

Fig. 24. Variation of the maximum spreading factor $\beta_{\max}$ with the Weber number $We$ for different power-law indices $n$.

Fig. 24 presents the maximum spreading factor $\beta_{max}$ for the three modes at different Weber numbers and power-law indices. In general, $\beta_{max}$ increases with $We$ because the stronger impact inertia promotes the lateral spreading along the substrate with a larger lateral extent. The overall trend here is consistent with the experimental findings on shear-thinning droplet impact by Yang *et al*. [62], who reported a marked increase in spreading with $We$. However, it is found from Fig. 24 that $\beta_{max}$ varies nonmonotonically with $n$. This nonmonotonic variation indicates that the influence of $n$ on droplet spreading cannot readily be explained by a single effective viscosity. As discussed above, the droplet bottom, central thin film and thicker peripheral region have different shear-rate and apparent-viscosity distributions at different $n$, and these local differences jointly affect the droplet maximum spreading. Actually, for shear-thinning power-law droplets, Liu established a scaling relationship for the maximum spreading factor and also demonstrated the importance of rheology in maximum spreading [63]. Furthermore, as revealed in Fig. 24, there is no unique correspondence between the maximum spreading factor and final impact mode. For example, in the case of $We=12$, the deposition after contact at $n=0.8$ and the air-film-mediated non-contact bouncing at $n=1.1 \sim 1.3$ have the same $\beta_{max}$ of 1.35. Despite reaching the same maximum lateral extent, the former forms a liquid-solid connection and fails to leave the substrate, whereas the latter remains separated from the surface by a gas film and ultimately rebounds. Similar behavior occurs under other conditions as presented in Fig. 24. These results indicate that even when droplets reach the same maximum spreading extent, their near-wall contact states and ultimate impact outcomes can differ markedly. Thus, a single critical $\beta_{max}$ cannot readily distinguish deposition after contact from bouncing. In this regard, the maximum spreading factor $\beta_{max}$ mainly reflects the lateral deformation accumulated from initial impact to maximum spreading. However, even when droplets attain the same maximum spreading extent, their internal velocity and apparent viscosity fields as well as their near-wall contact states may differ markedly, leading to distinct retraction dynamics and eventual detachment outcomes.

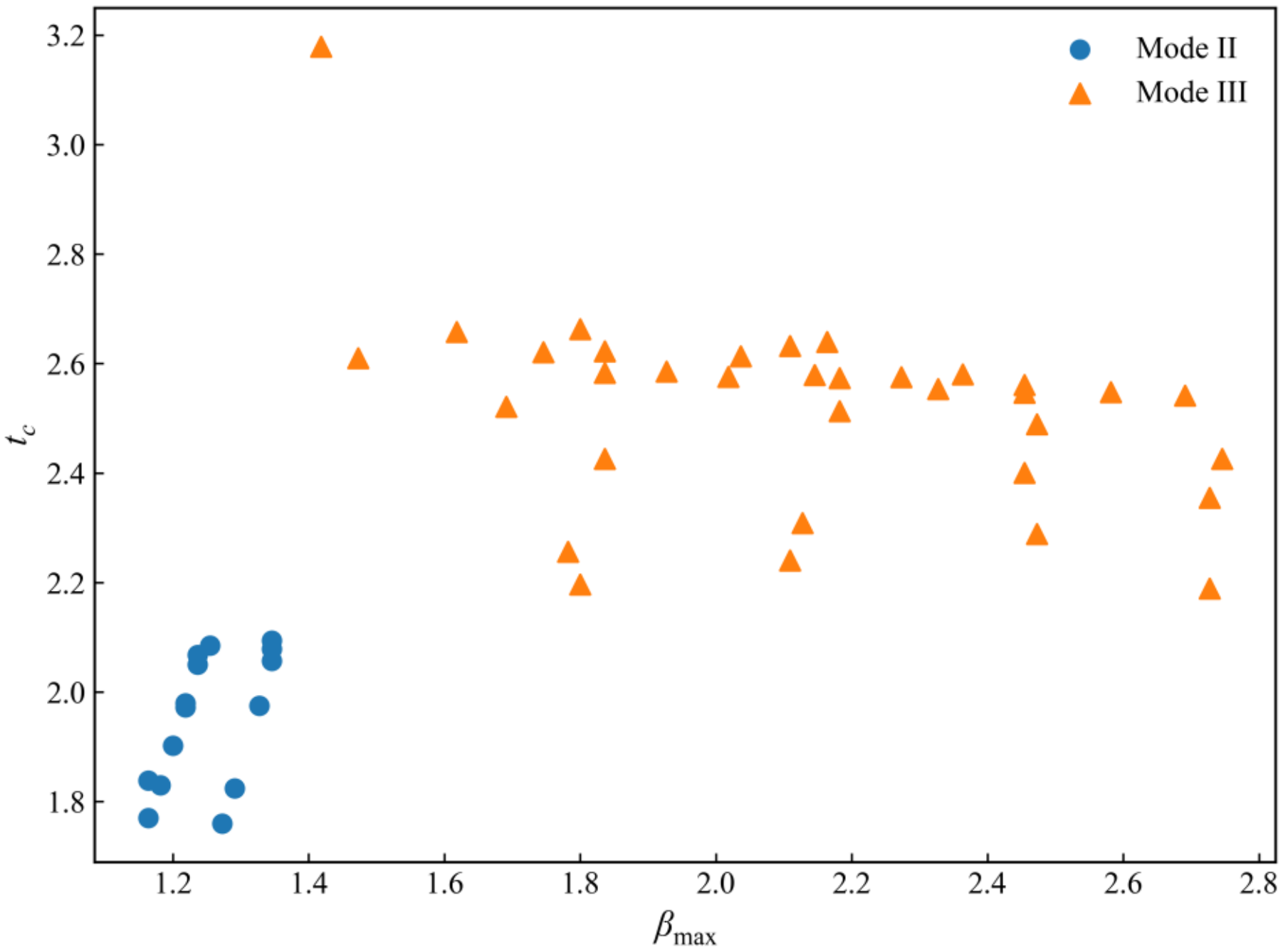

Fig. 25. Relationship between contact time $t_c$ and maximum spreading factor $\beta_{\mathrm{max}}$.

Fig. 25 further illustrates the relationship between the maximum spreading factor and contact time for Mode II and Mode III. Each point represents one case but without specifying its power-law index or Weber number. As can be seen, no simple monotonic relationship exists between $\beta_{max}$ and $t_c$. The $t_c$-$\beta_{\mathrm{max}}$ values for the air-film-mediated non-contact bouncing (Mode II) and the contact bouncing (Mode III) occupy relatively distinct data regions. The air-film-mediated non-contact bouncing occurs mainly at lower $We$, whereas the contact bouncing is more common at higher $We$. Meanwhile, droplets undergoing deposition after contact can attain maximum spreading factors comparable to those of droplets exhibiting either non-contact or contact bouncing. This further suggests that the final impact mode is not determined by a single critical spreading factor. For the contact bouncing, the contact time does not increase continuously with $\beta_{max}$. This feature is particularly evident for the case of $n=0.9$, $We=12$ as discussed above, which also lies clearly at the top of Fig. 25. Thus, the substantial increase in the contact time for this case is not primarily determined by the maximum spreading extent. A larger $We$ promotes spreading and increases the maximum lateral extent. On the other hand, it also changes the liquid-film morphology and peripheral liquid structure after the maximum spreading, thereby affecting capillary retraction. The above results indicate that the final departure time is determined not only by the lateral distance over which the droplet must retract but also by the retraction driving force, local rheological response and evolution of the near-wall liquid-solid connection. Overall, increasing the Weber number generally promotes radial spreading, but a larger maximum spreading extent does not produce a corresponding increase in contact time.

## 6. Conclusions

In this study, the impact dynamics of power-law fluid droplets on a flat hydrophobic substrate are systematically investigated using a non-orthogonal multiple-relaxation-time pseudopotential lattice Boltzmann method coupled with the Ostwald-de Waele power-law viscosity model. Particular emphasis is placed on the effects of the power-law index ($n$) and Weber number ($We$) on impact modes, spreading and retraction dynamics and contact time. Numerical simulations are conducted over the ranges of $n=0.4\sim1.6$ and $We = 8\sim150$. The main findings are summarized as follows:

(1) Three distinct impact modes are identified for power-law fluid droplets: deposition after contact, air-film-mediated non-contact bouncing, and contact bouncing. These modes are primarily distinguished by whether the near-wall gas film remains continuous throughout impact and, in the event of liquid-solid contact, whether the established liquid-solid connections disappear during retraction. By modulating the magnitude and spatial distribution of apparent viscosity in response to local variations in shear rate, the power-law index influences droplet-bottom deformation, near-wall radial spreading and subsequent capillary-driven retraction. The rheological effects thus extend beyond the spreading stage to the evolution of near-wall contact conditions and eventual droplet detachment.

(2) At lower Weber numbers, shear thickening suppresses rapid deformation of the droplet bottom, which favors the persistence of the intervening gas film and facilitating non-contact bouncing. For shear-thinning droplets that have established liquid-solid contact, the local rheological responses and viscous dissipation further influence their retraction dynamics and ability to detach from the substrate. As the Weber number increases, stronger impact inertia generally enhances the radial spreading and intensifies the compression of the near-wall gas film, which increases its susceptibility to rupture and promotes the formation of liquid-solid connections. Consequently, transitions from air-film-mediated non-contact bouncing to contact bouncing or deposition after contact are observed under certain parameter combinations.

At higher Weber numbers, the retraction process may also involve complex interfacial morphologies, including hollow liquid rings, slender liquid columns and satellite droplets.

(3) An $n$-$We$ phase diagram is constructed based on the impact outcomes obtained under different parameter combinations, with empirical correlations developed to delineate the transition boundaries between deposition and bouncing and between the two bouncing modes. The phase diagram characterizes the combined influence of rheological properties and impact inertia on droplet impact outcomes within the investigated parameter space.

(4) The dimensionless contact times for air-film-mediated non-contact bouncing range from 1.760 to 2.094, substantially shorter than those for contact bouncing (2.189-3.179). The longer contact times associated with contact bouncing can be attributed to the additional requirements for retraction of the wetted region and elimination of liquid-solid connections before eventual detachment. The maximum spreading factor generally increases with increasing Weber number but exhibits a nonmonotonic dependence on the power-law index. Notably, droplets attaining comparable maximum spreading factors may exhibit markedly different retraction dynamics, impact modes and contact times. This indicates that the maximum spreading factor alone is insufficient to characterize the subsequent retraction dynamics or serve as a unique criterion for distinguishing among the three impact modes.

Overall, the present results highlight the interplay between rheological responses and impact inertia in governing the evolution of near-wall gas films and liquid-solid connections. The persistence of the intervening gas film and the ability to eliminate established liquid-solid connections during retraction emerge as key factors in distinguishing the impact outcomes of power-law fluid droplets. These findings provide further physical insights into the mechanisms governing the impact dynamics of non-Newtonian droplets on hydrophobic substrates.

## Acknowledgements

This work is supported by the National Natural Science Foundation of China under Grant Nos. 52327809 and 52376054, and the Fundamental Research Funds for the Central Universities (No. 2026JG002). LW acknowledge the financial support from the National Natural Science Foundation of China (Grant Nos. 51776068).